\documentclass[aps,prl,twocolumn,superscriptaddress, floatfix]{revtex4-2}

\usepackage{graphicx}
\usepackage{xcolor}
\usepackage{amsmath}
\usepackage{enumitem}

\begin{document}


\title{Observation of a Canted Antiferromagnetic Modulation in Cr\textsubscript{5}Te\textsubscript{8} and its Role in Magnetoresistance}



\author{M. Vaninger}
 \affiliation{Department of Physics and Astronomy, University of Missouri, Columbia, MO}
\author{S. P. Kelley}
 \affiliation{Department of Chemistry, University of Missouri, Columbia, MO}
\author{F. Ye}
 \affiliation{Spallation Neutron Source, Oak Ridge National Lab, Oak Ridge, TN}
\author{X. Zhang}
 \affiliation{Jiangsu Provincial Key Laboratory of Advanced Photonics and Electronic Materials, School of Electron Science and Engineering, Nanjing University, Nanjing China}
 \affiliation{Shenzhen Institute for Quantum Science and Engineering, Southern University of Science and Technology, Guangdong, China}
\author{T. W. Heitmann}
 \affiliation{Department of Physics and Astronomy, University of Missouri, Columbia, MO}
 \affiliation{University of Missouri Research Reactor (MURR), University of Missouri}
 \affiliation{Materials Science and Engineering Institute, University of Missouri, Columbia, MO}
 \author{Z. Morgan}
 \affiliation{Spallation Neutron Source, Oak Ridge National Lab, Oak Ridge, TN}
\author{A. R. Mazza}
 \affiliation{Materials Science and Technology Division, Los Alamos National Lab, Los Alamos, NM}
\author{Yew San Hor}
 \affiliation{Department of Physics, Missouri University of Science \& Technology, Rolla, MO}
\author{Ali Sarikhani}
 \affiliation{Department of Physics, Missouri University of Science \& Technology, Rolla, MO}
\author{C. Conner}
 \affiliation{Department of Physics and Astronomy, University of Missouri, Columbia, MO}
\author{G. Bian}
 \affiliation{Department of Physics and Astronomy, University of Missouri, Columbia, MO}
  \affiliation{Materials Science and Engineering Institute, University of Missouri, Columbia, MO}
\author{P.F. Miceli}
\email[Corresponding Author: ]{micelip@missouri.edu}
 \affiliation{Department of Physics and Astronomy, University of Missouri, Columbia, MO}
  \affiliation{Materials Science and Engineering Institute, University of Missouri, Columbia, MO}

\begin{abstract}
{Magnetism in van der Waals materials has generated extensive interest because of the plethora of unusual physical properties that can be observed, including topological effects and spin-canting, where the molecularly thin layers can be useful for spintronic applications.  One such compound is the metallic ferromagnet Cr\textsubscript{5}Te\textsubscript{8}, with intercalated Cr separating the molecular CrTe\textsubscript{2} ferromagnetic layers, where an unusually large negative magnetoresistance is observed over a very narrow temperature range.  Here, neutron scattering measurements reveal an unexpected canted antiferromagnetic modulated phase in Cr\textsubscript{5}Te\textsubscript{8} – the first atomic-scale evidence of ordered canted magnetic moments in the Cr\textsubscript{1+x}Te\textsubscript{2} family of compounds.  The mechanism for the large magnetoresistance is shown to originate directly from the canting of the magnetic moments.  A small magnetic field is observed to remove the canting at the same rate as the change in magnetoresistance, and it drives the system into the lower-resistance ferromagnetic phase.  The existence of the canted moment phase is shown to be essential for the magnetoresistance effect and it acts as a novel switch for the magnetoresistance.}
\end{abstract}

\maketitle

\section{Introduction}

There is extensive interest in two-dimensional (2D) van der Waals magnets, both for their novel physical behavior and for their potential application in spintronics.  In cases where inversion-symmetry is broken, van der Waals materials with spin-orbit interactions arising from heavy elements can exhibit canted moments that result in unexpected magnetotransport behavior.  Examples include the topological Hall effect \cite{Takagi2023,Zarezad2024}, large Hall conductivities \cite{Park2023, Ghimire2018, Wu2019}, and the electrical switching of chiral antiferromagnets \cite{Singh2025,Zheng2025}.  Canted magnetic systems can exhibit complex magnetic phase diagrams as well as enable the formation of skyrmions \cite{ZhangSkyrmionFeGaTe2024,Tokura2021}.  In this paper, we show that a canted antiferromagnetic phase can also act as a simple switch to activate a large magnetoresistance effect at a low field using the normal resistance of an itinerant ferromagnet.  

Cr\textsubscript{5}Te\textsubscript{8} is a metallic ferromagnet (FM) with a transition temperature T\textsubscript{C}=155 K and it has a strong perpendicular magnetic anisotropy (PMA).  Interestingly, it exhibits a large (10\%) negative magnetoresistance (MR) that occurs over a very narrow 25 K temperature range just above T\textsubscript{C} \cite{Zhang2022}.  Cr\textsubscript{5}Te\textsubscript{8} belongs to an intriguing family of compounds, Cr\textsubscript{1+x}Te\textsubscript{2} with 0 $\leq$ x $\leq$ 1, which have additional Cr intercalated between the molecular van der Waals layers of CrTe\textsubscript{2}.  At higher Cr concentrations the magnetic anisotropy switches from perpendicular to in-plane \cite{ZhangSkyrmion2023}.  In addition to the large MR, a range of interesting magnetic properties have been reported in these systems, including complex magnetic phase diagrams having canted moments \cite{Wang2024_cantedmoment, Jiang2022, Bigi2025Bilayer}, the observation of skyrmions \cite{ZhangSkyrmion2023, Saha2022} and the topological Hall effect \cite{ZhangSkyrmion2023, Rho2025Designing}.  Although phase diagrams with both FM and AFM phases that include canted moments have been suggested from magnetization studies of various compositions of these compounds \cite{Zhang2022, Wang2024_cantedmoment, Jiang2022},  no direct atomic-scale magnetic structure measurements have been made of these systems that reveal such canted magnetic phases \cite{Cao2019,HAMASAKI1975895,HUANG20081099,Andresen1970}.

Large magnetoresistance can occur in a variety of physical circumstances.  Synthetically fabricated metallic heterostructures, which are well known for their applications in magnetic recording media, exhibit strong spin-dependent scattering effects from magnetically polarized itinerant electrons where the resistance changes when the direction of the moment of one of the ferromagnetic layers is reversed by the application of a magnetic field ("Giant MR" or GMR) \cite{Thompson2008, Fert1988, Grunberg1989, Parkin1991}.
Other examples include tunneling MR oxides that exhibit orders of magnitude change in MR (“colossal MR”, or CMR) \cite{Fu_TMR2024, Tanaka_2025,GUPTA199924,Wang2024,Christensen2024}. MR has been observed in van der Waals materials for both metals and semiconductors, including graphene\cite{Huang2025, Xin2023}.  In semiconductors, the spin-orbit coupling can shift electronic bands in a magnetic field\cite{Zhu2022} and CMR has been observed in a ferrimagnetic nodal-line semiconductor \cite{Ni2021, Gu2024, Ye2022}. 

\begin{figure*}[!t]
    \centering
    \includegraphics[width=\linewidth,height=0.5\textheight,keepaspectratio]{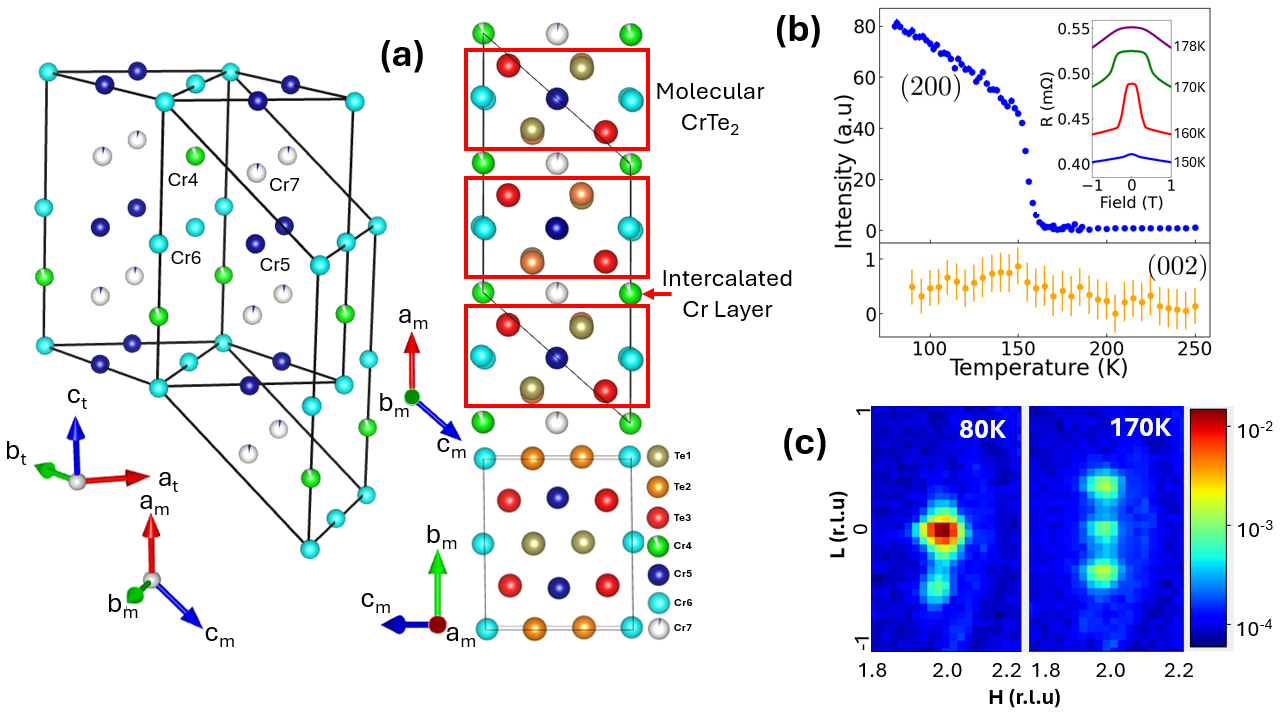}
    \caption{(a) Cr\textsubscript{5}Te\textsubscript{8} has a monoclinic crystal structure that can also be approximately referenced to a trigonal unit cell, with both cells shown only for the Cr sites in the left figure. Filled circles indicate fully occupied sites (Cr5 and Cr6) residing in the molecular CrTe\textsubscript{2} van der Walls layers whereas partially filled circles indicate partially occupied Cr sites (Cr4 and Cr7) in proportion to the filling of the circles, in the intercalated layer. The right figure shows the side and top view of the structure. Unless otherwise indicated, Miller indices are referenced to the trigonal cell for simplicity.   (b) Neutron diffraction of the (200) intensity measured versus temperature reveals the FM order parameter (top) while the (002) intensity (bottom) exhibits no magnetic contribution, which is consistent with the FM moments being oriented perpendicular to the molecular layers. The inset shows the MR taken from ref.\cite{Zhang2022}.  (c) A strong ferromagnetic (200) Bragg reflection is observed at 80 K. The weak peak below it is a (200) reflection from a small crystalline twin. At 170 K two satellite peaks appear at (2 0 ±\(\frac{1}{3}\)) on either side of a weak nuclear (200) peak (with the crystalline twin peak now weak and unobservable), indicating a magnetic modulation along the c-axis with a period of three unit cells.   }
    \label{fig:Fig1}
\end{figure*}

In this paper, we elucidate the mechanism that causes the large negative MR effect in Cr\textsubscript{5}Te\textsubscript{8}, using neutron scattering to investigate the magnetic behavior of this compound at the atomic scale.  A modulated canted antiferromagnetic (MCAFM) phase is observed over the narrow temperature range for which the MR effect occurs.  Field-dependent measurements reveal that the canting is quenched by the field at the same rate as the change of the MR.  Removing the canting drives the MCAFM phase into the FM phase, which has a lower resistance.  Therefore, the canted magnetic structure enables a novel mechanism for switching the resistance of an itinerant ferromagnet between its paramagnetic (PM) and ferromagnetic values.  

\begin{figure*}[!t]
    \centering
    \includegraphics[width=0.95\linewidth,height=0.5\textheight,keepaspectratio]{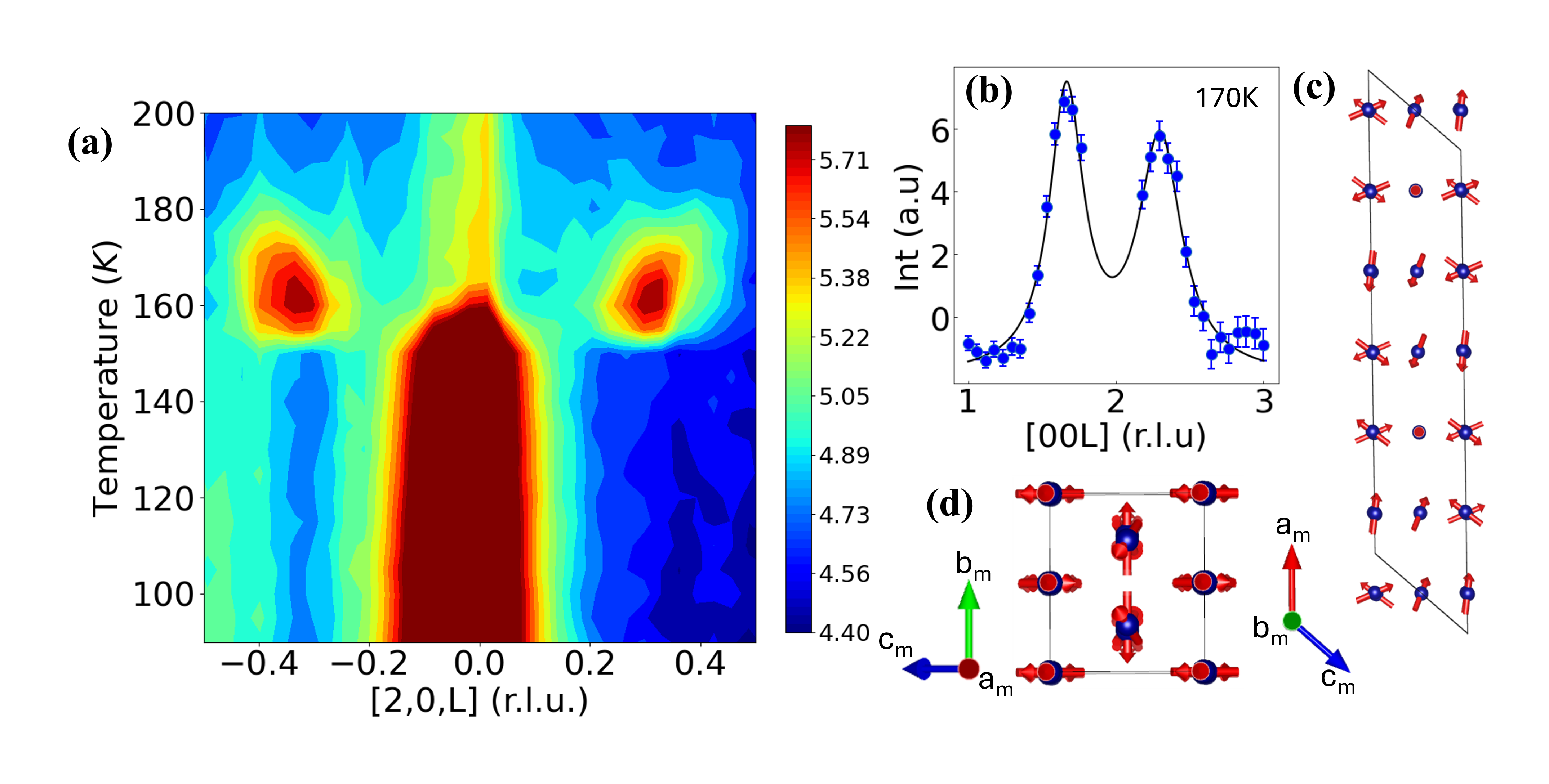}
    \caption{(a) Color plot showing the evolution of the (200) and (2 0  ±\(\frac{1}{3}\)) intensities with temperature.  The satellites exists over a narrow 25 K temperature range above the T\textsubscript{C} of the FM phase.  (b) Satellites peaks at (0 0  2±\(\frac{1}{3}\)) demonstrate that the modulated magnetic phase has a significant component of its magnetic moments oriented parallel to the molecular layers, clearly indicating a canted magnetic structure.  (c) and (d) show two projected views of the canted moment orientations of the $C2/m$ modulated canted antiferromagnetic (MCAFM) phase. As discussed in the text, the canted moments are the essential feature for controlling the MR effect.  }
    \label{fig:Fig2}
\end{figure*}

 \section{Results and Discussion}\label{sec2}

The crystal structure of Cr\textsubscript{5}Te\textsubscript{8} consists of 2D layers of CrTe\textsubscript{2} – the van der Waals molecular layers – separated by an additional layer of Cr, which is referred to as the “intercalated layer”.  X-ray and neutron crystallography performed on our samples gives the space group $C2/m$ and a structure that is very similar to the monoclinic structure previously reported in the literature \cite{BENSCH1997}. Experimental details are given in the Supplementary Information. A diagram of the crystal structure is shown in Figure 1(a), where the unit cell contains two molecular layers and two intercalated layers.  Because the $C2/m$ structure is very close to trigonal, we will utilize a trigonal coordinate system for simplicity, with the trigonal c-axis oriented perpendicular to the molecular layers (see Figure 1(a)).  A key feature of this compound is the two vacancy sites in the intercalated layer, with one site of Cr4 and two sites of Cr7 within one intercalated layer.  Our structural refinement shows that when accounting for pseudo-merohedral twinning, which is inevitable in these monoclinic structures, the Cr4 site is found to exhibit near complete occupancy whereas the Cr7 sites are nearly unoccupied, to within experimental error.  This arrangement also leads to a stoichiometric endpoint, giving Cr\textsubscript{5}Te\textsubscript{8}. It is noted that there is a trigonal variant of Cr\textsubscript{5}Te\textsubscript{8} which is slightly Cr deficient and exhibits a slightly higher T\textsubscript{C} \cite{BENSCH1997}. Because the intercalated layer likely provides an exchange coupling between the magnetic molecular layers, the structure of the intercalated layer is important.  Therefore, it is possible that disorder from partial occupancy in the intercalated layer plays a role in the magnetic interlayer coupling \cite{Ying2025}.

The temperature-dependent (200) intensity from neutron diffraction, shown in Figure~\ref{fig:Fig1}(b), gives the FM order parameter with a transition temperature at $T_C = 155$ K. Figure~\ref{fig:Fig1}(b) also shows that the (002) intensity exhibits no temperature dependence, indicating that there is no magnetic contribution to the peak with the residual temperature-independent intensity being nuclear in origin. This observation confirms the PMA of the FM order according to the magnetic scattering extinction rule when the scattering vector is oriented along the magnetic moment \cite{lovesey2}. Analysis and refinement of the FM structure shows that ordered moments occur only for the Cr in the molecular layers, with no detectable ordered moment on the intercalated Cr sites. The ordered moment at low temperature was determined to be $2.7 \pm 0.3~\mu_B$ per Cr in the molecular layers, which is consistent with a previous study of a similar compound that was in the trigonal phase \cite{Cao2019}.

A striking feature of monoclinic Cr$_5$Te$_8$ is the large negative magnetoresistance that occurs in a very narrow temperature range above $T_C$, which is shown in the inset to Figure~\ref{fig:Fig1}(b) \cite{Zhang2022}. Neutron scattering from single crystals of monoclinic Cr$_5$Te$_8$ reveals the origin of this effect. 
Figure~\ref{fig:Fig1}(c) shows data collected at two temperatures, below and above the FM $T_C$. The intensity of the (200) reflection at 80 K is dominated by magnetic diffraction from the FM order. At 170 K the (200) reflection reduces to a small nuclear peak in the absence of FM order, and two satellites appear at $(2, 0, \pm \frac{1}{3})$ that indicate a tripling of the magnetic unit cell along the direction perpendicular to the van der Waals layers. From the temperature dependence of the transition from FM order to the magnetically modulated phase, shown in Figure~\ref{fig:Fig2}(a), it is apparent that the FM order vanishes abruptly followed by the onset of the modulated phase, which exists above $T_C$ over a very narrow temperature range, from about 155 K to 180 K.

The magnetic moments in the modulated phase are canted, which is key to the large magnetoresistance effect, as we will demonstrate. The canting of the moments is simply demonstrated by the appearance of strong satellite intensities at $(0, 0, 2 \pm \frac{1}{3})$, shown in Figure~\ref{fig:Fig2}(b). Because magnetic scattering is forbidden when the scattering vector is oriented along the moments \cite{lovesey2}, these satellites can only appear if the moments have a significant in-plane component. The appearance of intensity in this region of reciprocal space is in sharp contrast to the FM phase where no magnetic intensity is observed at the (002) due to the PMA. Because we also observe satellites at $(2, 0, \pm \frac{1}{3})$, which has a scattering vector predominately in the plane, we know the moments in the modulated phase have \textit{both} in-plane and out-of-plane components. Therefore, the modulated phase consists of canted moments.


A full refinement of 72 magnetic satellite reflections was performed to obtain the magnetic structure of this modulated canted antiferromagnetic (MCAFM) phase. Details of the analysis are given in the Supplementary Information. Figure~\ref{fig:Fig2}(c) and Figure~\ref{fig:Fig2}(d) show the refined model with the MCAFM structure in a $C2/m$ magnetic superspace symmetry.  The MCAFM structure has magnetic moments only on the Cr sites in the molecular layers, with no contribution from the intercalated Cr layers - similar to the FM phase. The Cr5 sites exhibit a spin spiral structure through the tripled unit cell with its magnetic moment lying in a plane that is tilted approximately 20 degrees from the modulation vector (the c-axis).  The Cr6 moment spirals in a plane containing the modulation vector and a vector perpendicular to it.  Both Cr5 and Cr6 exhibit an ordered moment of $1.80(3)\,\mu_B$, which is reasonable for Cr$^{3+}$ considering the strong thermal fluctuations that are present in the FM order parameter at this temperature in Figure~\ref{fig:Fig1}(b).  The significant canting of this modulated antiferromagnetic phase turns out to be essential for the large negative magnetoresistance effect.

\begin{figure}[!t]
    \centering
    \includegraphics[width=1\linewidth]{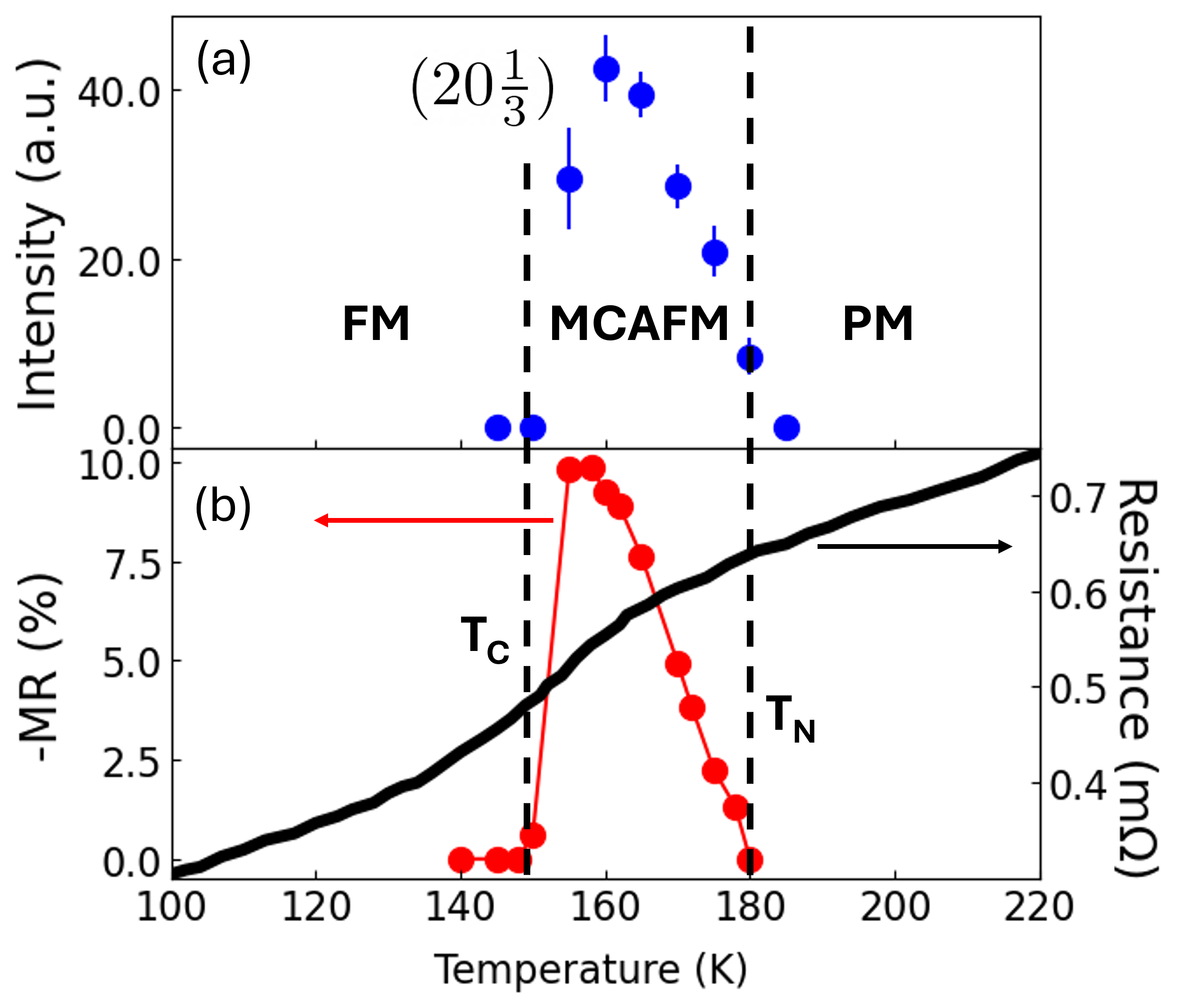}
    \caption{(a) The temperature dependence of the satellite intensity for the MCAFM phase is compared with (b) the magnetoresistance (circles). The essentially identical temperature dependence of the MCAFM order parameter and the MR reveal their close relationship. The two vertical dashed lines mark transition temperatures: T\textsubscript{C} for the FM-MCAFM transition and T\textsubscript{N} for the MCAFM-PM transition.  The solid curve in (b) shows the \textit{zero-field} resistance of Cr\textsubscript{5}Te\textsubscript{8} taken from ref. \cite{Zhang2022}, which decreases significantly at the FM transition, as is typical for itinerant ferromagnets. This change in electronic spin-dependent scattering can also be controlled by switching the MCAFM phase into the FM phase with an applied field, which leads to the MR effect.  }
    \label{fig:Fig3}
\end{figure}

The direct relationship of the MCAFM phase to the MR is demonstrated in Figure~\ref{fig:Fig3}. As shown in Figure~\ref{fig:Fig3}(a), the temperature dependence of the satellite intensity of the MCAFM phase is essentially identical to the temperature dependence of the MR, shown in Figure~\ref{fig:Fig3}(b) which was taken from ref. \cite{Zhang2022}. Therefore, the MCAFM phase and the MR are clearly linked to each other. It is noted that the MCAFM phase was also observed in a second crystal and it exhibited a similar temperature dependence as in Figure~\ref{fig:Fig3}(a) -- see the Supplementary Information.

\begin{figure}[!t]
   \centering
   \includegraphics[width=0.95\linewidth]{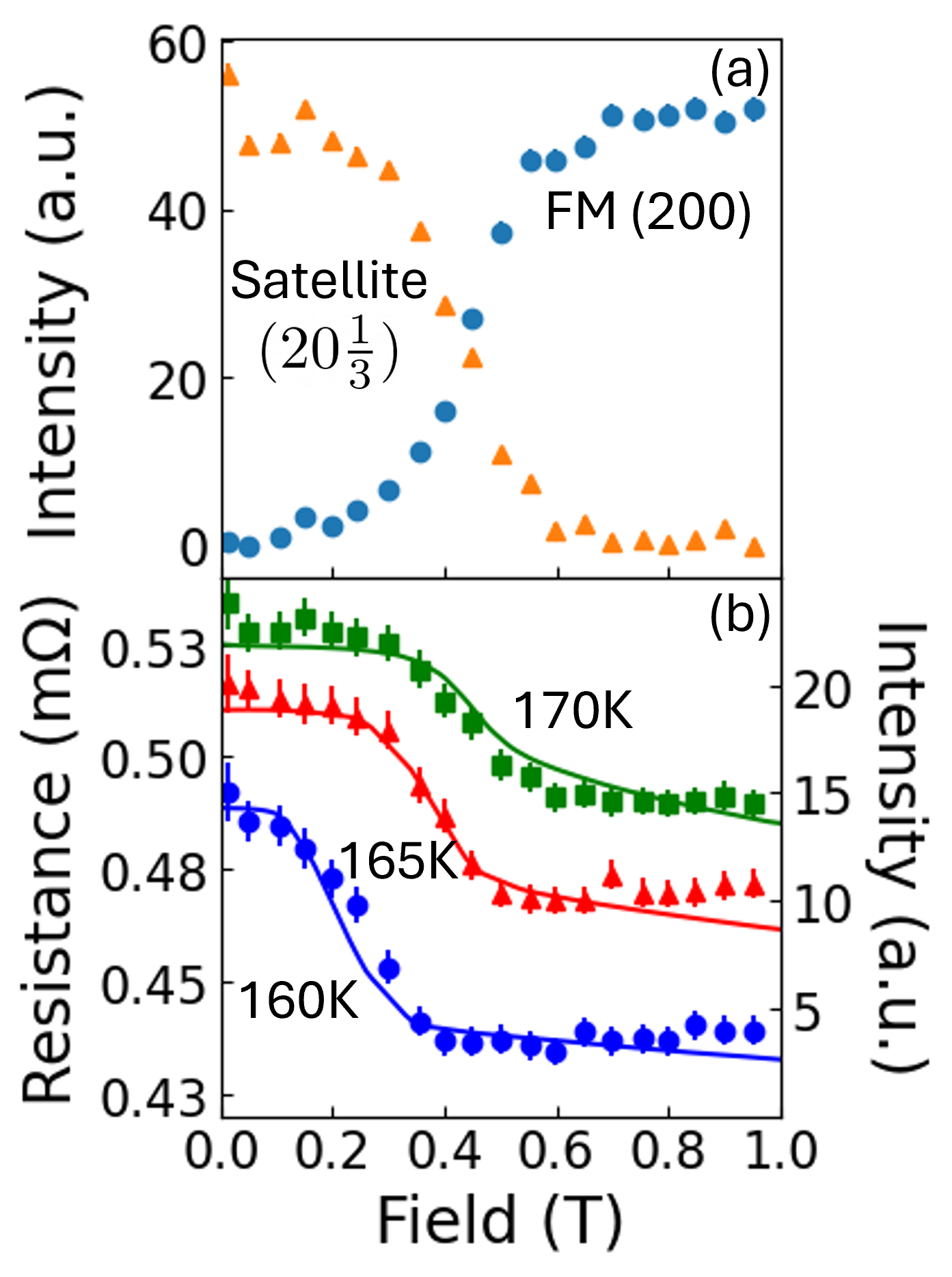}
   \caption{(a) With the application of a magnetic field perpendicular to the molecular layers (along the easy axis) at 170K, the satellite intensity decreases whereas the FM intensity increases, indicating that the field converts the MCAFM phase into the FM phase. The satellite intensity is multiplied by 3. (b) The decrease of the satellite intensity (symbols) and the decrease of resistance (curves - taken from ref. \cite{Zhang2022}) with applied field are shown to closely track each other, including the shift to higher field with increasing temperature.  It shows that eliminating the canted moments reduces the resistance.  }
    \label{fig:Fig4}
\end{figure}

To further explore the connection between the MCAFM phase and the MR, a magnetic field was applied, \textit{in situ}, during neutron diffraction measurements.  Figure~\ref{fig:Fig4} shows that the application of a small magnetic field perpendicular to the van der Waals layers in the MCAFM phase removes the canting of the moments and drives the system into the FM phase. This effect can be seen in Figure~\ref{fig:Fig4}(a) where, at 170 K, the decrease in satellite intensity with increasing field occurs concomitantly with the increase of the FM intensity. In contrast, there is no change in either the satellite or FM intensities when the field is applied in-plane, which we measured up to 1 T.  This result demonstrates that a field applied along the c-axis removes the canting and drives the MCAFM phase into the FM phase. 

The magnetic field response of the MCAFM phase, therefore, plays the key role in the MR by facilitating a switching mechanism for the magnetoresistance. With no applied field, the temperature dependence of the resistance of Cr\textsubscript{5}Te\textsubscript{8} decreases below the ferromagnetic transition temperature, as shown by the solid curve in Figure~\ref{fig:Fig3}(b). It exhibits the typical behavior of a ferromagnetic metal where the resistance is lower in the FM phase due to the reduction in spin-dependent scattering of electrons when the moments are aligned in an itinerant ferromagnet \cite{Laad2024}. Other than the monotonic metallic temperature dependence, there is no marked change in the resistance between the paramagnetic and MCAFM phases near 180 K, presumably because the multiple orientations of the canted moments in the MCAFM scatter electrons similarly to a paramagnet. The application of a magnetic field perpendicular to the van der Waals layers in the MCAFM phase drives the system into the FM phase where the resistance reaches its lower FM value. This effect is directly demonstrated in Figure~\ref{fig:Fig4}(b) where the resistance is plotted along with the satellite intensity as a function of applied field. It can be seen that the decrease in satellite intensity directly tracks the decrease in resistance with applied field, including the temperature-dependent shift of the field at which the transition occurs. It is emphasized that without the canted moments of the MCAFM phase, the system would simply be paramagnetic above $T_C$ and the moments could not be effectively aligned by a small field. Therefore, the presence of the \textit{ordered} MCAFM phase just above the FM T$_C$ enables the switching of the resistance between its PM and FM values.

The exact origin of the canted moments requires further investigation. The low symmetry of the monoclinic crystal structure and a spin-orbit interaction from the Te are important factors which could lead to a Dzyaloshinskii-Moriya asymmetric exchange interaction (DMI) \cite{Cui2024,Liu2025,Moriya1960,Parish2025,Lin2024}. While DMI is generally associated with non-centrosymmetric crystal structures and the $C2/m$ space group of Cr$_5$Te$_8$ is centrosymmetric, it is noted that the lack of local inversion symmetry is the only requirement for an asymmetric exchange, even if the overall crystal structure is centrosymmetric \cite{Cui2024, Moriya1960}.
Rho et al. have discussed the strong effect of DMI in Cr$_{1+x}$Te$_{2}$ compounds and its relationship to the topological Hall effect \cite{Rho2025Designing}. 
The \textit{local} inversion symmetry around the Cr in the molecular van der Waals layer is indeed broken by the highly occupied Cr4 site which appears only on one side of the Cr6 site in the molecular layer (see Figure~\ref{fig:Fig1}(a)). The consequence is that the Te ions are further from the Cr6 on the Cr4 side than on the opposite side, which leads to Cr-Te bond lengths that are 0.03~\AA{} longer on one side than on the other. Interestingly, this effect from the intercalated Cr layer likely operates more generally across the family of Cr$_{1+x}$Te$_2$ compounds where skyrmions have been observed \cite{ZhangSkyrmion2023, Saha2022}.

A complex modulated antiferromagnetic phase with canted moments that exist over a very narrow temperature range above the $T_C$ of a FM phase is surprising. The mechanism that causes a tripling of an already large unit cell perpendicular to the molecular layers when the intervening intercalated Cr does not exhibit an ordered moment is unclear. In fact, as will be discussed elsewhere, we find that the intercalated Cr only weakly orders antiferromagnetically at a much lower temperature \cite{Vaninger2025}. Understanding these intriguing effects will require further investigation.

In summary, we have shown that the magnetoresistance effect in Cr$_5$Te$_8$ is due to the presence of a canted antiferromagnetic modulated phase that occurs above the ferromagnetic $T_C$ in the same narrow temperature range that the large magnetoresistance effect is observed. The application of a small magnetic field drives the canted magnetic ordering into the ferromagnetic phase and, with it, switches the resistance from its paramagnetic value to its lower resistance for the itinerant ferromagnetic. Importantly, these results reveal a new pathway to large magnetoresistance effects in metallic ferromagnets of two-dimensional van der Waals materials, which are ubiquitous and exhibit a plethora of structural configurations that can be manipulated for novel and interesting magnetoelectric effects.

\section{Experimental Methods}\label{sec3}
Single crystals of Cr$_{5}$Te$_{8}$ were synthesized by the self-flux growth method, as described in the Supplementary Information (SI). Smaller crystals from the batch were analyzed by single crystal x-ray diffraction to determine their crystal structure. 
Magnetoresistance measurements were also measured on crystals from this batch, and those results were reported in ref. \cite{Zhang2022}.
Larger crystals were used for neutron scattering measurements that explored both the crystal structure and the magnetic ordering. 

A large 69 mg crystal was investigated by neutron scattering, performed on the CORELLI instrument at the Spallation Neutron Source at Oak Ridge National Laboratory. As a white beam time-of-flight instrument, CORELLI collects neutron diffraction over a large volume of reciprocal space, which makes the instrument ideally-suited for exploring the MCAFM phase that is reported in this manuscript. Experiments we performed in two sets. In the first set, a closed-cycle refrigerator was used to vary the temperature from 4K to just below room temperature.  In a second set of experiments, a vertical field 5 T magnet with liquid cryogen cooling was used to explore the field and temperature dependence of the magnetic ordering. Details about data collection and analysis, crystal structure determination and magnetic structure determination are provided in the SI.

A 66 mg crystal was also investigated to demonstrate the existence of the MCAFM phase on another crystal.  These measurements were performed using a triple axis instrument (TRIAX) at the University of Missouri Research Reactor (MURR). The crystal was mounted in a closed-cycle refrigerator for temperature dependent measurements of the MCAFM phase. More details are presented in the SI, along with the results of these confirmational measurements.

\subsection*{Author Contributions}

\textbf{M.V.}: Formal Analysis, Methodology, Visualization, Writing.
\textbf{S.P.K.}: Formal Analysis, Investigation.
\textbf{F.Y.}:  Data Curation, Investigation, Resources, Software.
\textbf{X.Z.}: Investigation, Resources.
\textbf{T.W.H.}: Investigation, Resources.
\textbf{Z.M.}: Data Curation, Investigation, Software.
\textbf{A.R.M.}: Investigation.
\textbf{Y.-S.H}: Investigation, Resources.
\textbf{A.S.}: Investigation, Resources.
\textbf{C.C}: Investigation.
\textbf{G. B.}: Investigation, Resources.
\textbf{P.F.M.}: Conceptualization, Investigation, Methodology, Project Administration, Resources, Supervision, Writing.

\subsection*{Acknowledgments}
This research used the Spallation Neutron Source, a DOE Office of Science User Facility, operated by the Oak Ridge National Laboratory. The beam time was allocated to Corelli on proposal numbers IPTS-28114 and IPTS-29733. G.B. was supported by the U.S. Department of Energy, Office of Science, Office of Basic Energy Sciences, Division of Materials Science and Engineering, under Grant No. DE-SC0024294. Support for neutron scattering measurements at the University of Missouri Research Reactor (MURR) is gratefully acknowledged.  We also gratefully acknowledge fruitful discussion with Dr. Branton Campbell.

\subsection*{Conflicts of Interest}

The authors declare no conflicts of interest.

\subsection*{Data Availability Statement}

The data that support the findings of this study are available from the corresponding author upon reasonable request.


\subsection*{References}
\bibliography{preprint}

\end{document}



\title{Supplemental Materials for "Observation of a Canted Antiferromagnetic Modulation in Cr\textsubscript{5}Te\textsubscript{8} and its Role in Magnetoresistance"}



\author{M. Vaninger}
 \affiliation{Department of Physics and Astronomy, University of Missouri, Columbia, MO}
\author{S. P. Kelley}
 \affiliation{Department of Chemistry, University of Missouri, Columbia, MO}
\author{F. Ye}
 \affiliation{Spallation Neutron Source, Oak Ridge National Lab, Oak Ridge, TN}
\author{X. Zhang}
 \affiliation{Jiangsu Provincial Key Laboratory of Advanced Photonics and Electronic Materials, School of Electron Science and Engineering, Nanjing University, Nanjing China}
 \affiliation{Shenzhen Institute for Quantum Science and Engineering, Southern University of Science and Technology, Guangdong, China}
\author{T. W. Heitmann}
 \affiliation{Department of Physics and Astronomy, University of Missouri, Columbia, MO}
 \affiliation{University of Missouri Research Reactor (MURR), University of Missouri}
 \affiliation{Materials Science and Engineering Institute, University of Missouri, Columbia, MO}
 \author{Z. Morgan}
 \affiliation{Spallation Neutron Source, Oak Ridge National Lab, Oak Ridge, TN}
\author{A. R. Mazza}
 \affiliation{Materials Science and Technology Division, Los Alamos National Lab, Los Alamos, NM}
\author{Yew San Hor}
 \affiliation{Department of Physics, Missouri University of Science \& Technology, Rolla, MO}
\author{Ali Sarikhani}
 \affiliation{Department of Physics, Missouri University of Science \& Technology, Rolla, MO}
\author{C. Conner}
 \affiliation{Department of Physics and Astronomy, University of Missouri, Columbia, MO}
\author{G. Bian}
 \affiliation{Department of Physics and Astronomy, University of Missouri, Columbia, MO}
  \affiliation{Materials Science and Engineering Institute, University of Missouri, Columbia, MO}
\author{P.F. Miceli}
\email[Corresponding Author: ]{micelip@missouri.edu}
 \affiliation{Department of Physics and Astronomy, University of Missouri, Columbia, MO}
  \affiliation{Materials Science and Engineering Institute, University of Missouri, Columbia, MO}

\maketitle

\renewcommand{\thesection}{S\arabic{section}}
\renewcommand{\thetable}{S\arabic{table}}
\renewcommand{\thefigure}{S\arabic{figure}} 

\section{Crystal Growth}

Cr\textsubscript{5}Te\textsubscript{8} single crystals were synthesized using a self-flux method using high-purity elemental Cr (99.99\%) and Te (99.999\%) materials from Alfa Aesar.  A mixture of Cr and Te with an optimized molar ratio equivalent to 1:6 was sealed in evacuated quartz ampoules. It was then heated to 1050 C and maintained at that temperature for one day to allow for sufficient homogenization, followed by slow cooling to 700 C for a period of one week. Once the furnace reached 700 °C, the excess flux was removed from the crystals by centrifugation.  This procedure is identical to the one used in ref \cite{ZhangSup}.

\begin{figure}[!h]
    \centering
    \includegraphics[width=0.75\linewidth]{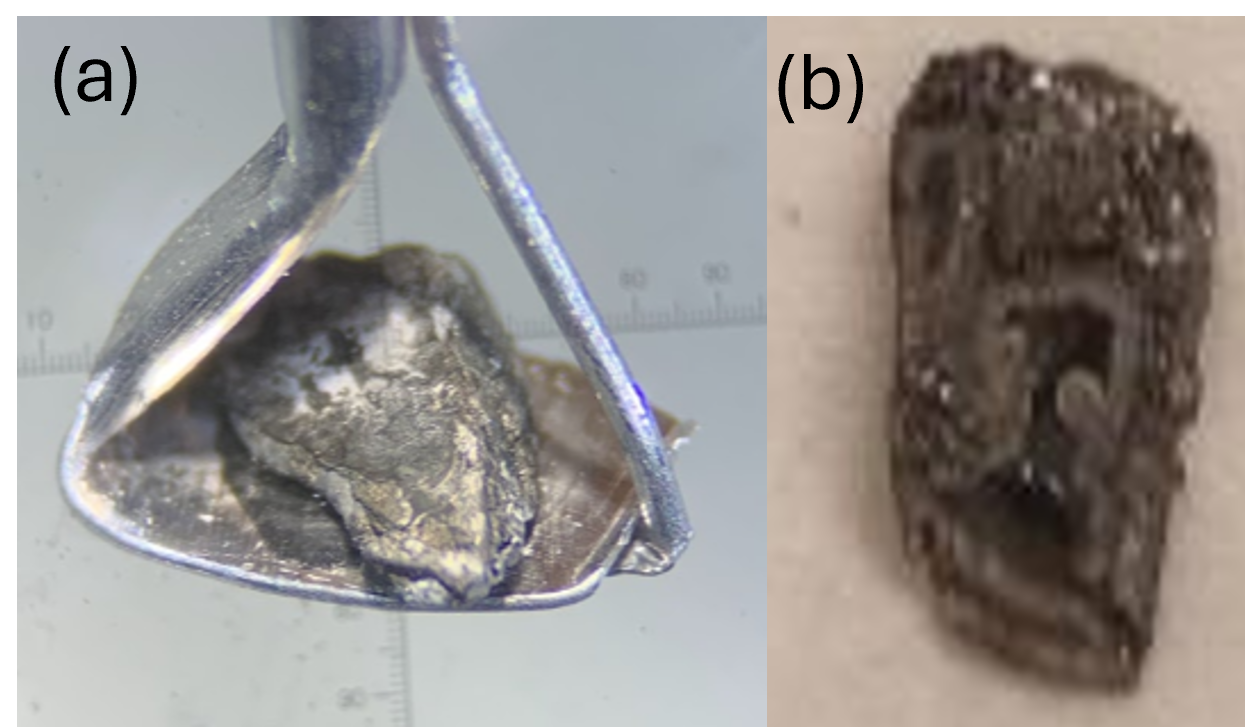}
    \caption{(a) 69 mg single crystal measured on CORELLI at the SNS. (b) 66 mg single crystal measured on TRIAX at MURR}
    \label{fig:Samples}
\end{figure}

\section{X-Ray Diffraction}

Single crystals suitable for XRD diffraction were fractured from larger crystalline specimens and isolated under a stereomicroscope illuminated by reflection. Crystals were evaluated for suitability by their mechanical resilience on handling, the reflectivity of their faces, and the spot profiles in the diffraction photographs. Diffraction data was collected under ambient conditions on a Bruker D8 Venture diffractometer with a Photon II CMOS area detector using Mo-K$\alpha$ radiation from a microfocus source (Bruker AXS, Madison, WI). For each crystal a hemisphere of data was measured independent of the presumed unit cell using strategies of scans about the omega and phi axes with 0.5$^{\circ}$ frames widths. The Bruker Apex4 software suite was used for data collection, unit cell determination, absorption correction and scaling, and space group evaluation \cite{Apex4Sup}.  Crystal structures were solved by direct methods as implemented in SHELXS v.2013 \cite{SheldrickSup}  and refined by full matrix least squares refinement against F2 using SHELXL v.2019/ 3 \cite{Sheldrick2Sup}. 

\section{Neutron Scattering Measurements}

\begin{figure}[!h]
    \centering
    \includegraphics[width=0.75\linewidth]{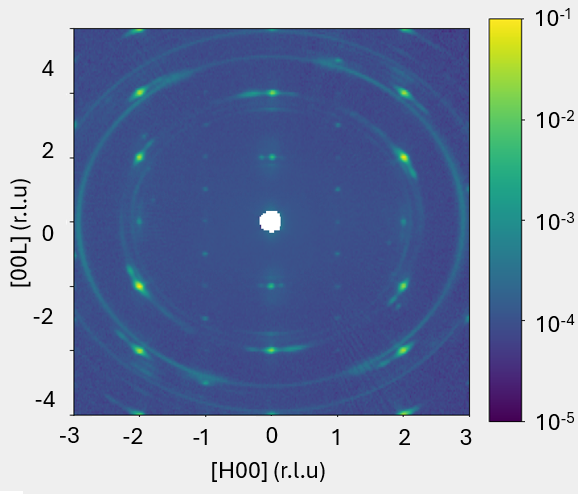}
    \caption{$K = 0$ slice of a CORELLI reciprocal space map taken at 200 K. The map is referenced to a trigonal reciprocal lattice.}
    \label{fig:RecipSpace_map}
\end{figure}

The data reported in the manuscript investigated the 69 mg single crystal shown in Fig. \ref{fig:Samples}(a) using the CORELLI instrument at the Spallation Neutron Source (SNS) at Oak Ridge National Laboratory (ORNL) \cite{FengSup}.  It is a time-of-flight neutron scattering instrument that enables the measurement of large volumes of reciprocal space simultaneously, yielding comprehensive three-dimensional reciprocal space maps (Fig. \ref{fig:RecipSpace_map}).

Measurements were performed at four temperatures: 6 K, 80 K, 170 K, and 200 K.  Following these full-map measurements, temperature-dependent studies focused on the (200) and (002) Bragg peak regions by acquiring smaller region-of-interest (ROI) maps. These ROI scans were collected over a temperature range from 90 K to 250 K.

Reducing the CORELLI data from the measurement into a list of Bragg intensities was done using ORNL’s internally developed peak-finding algorithm, Garnet \cite{GarnetORNL}. 
The number of reduced reflections was 819 at 200 K, 827 at 170 K, 746 at 80 K, and 877 at 6 K. 

Many non-integer peaks were very weak reflections that Garnet struggled to index, so instead they were manually located and refined using linescans from the large reciprocal space maps offered by CORELLI. These reflections consist of two types: twins and satellites (at 170 K). These peaks were modeled using Lorentzian line shapes.

The CORELLI instrument has a correlation chopper that, when used, selects only the elastically scattered neutrons \cite{FengSup}. The data shown in the manuscript have the correlation chopper turned off, which means that the data is energy integrated.  Measurements utilizing the correlation chopper were also performed.  The results showed no change in satellite intensity, indicating that the satellites comprise elastic scattering and that the magnetic modulation is static in nature.

To explore field-dependent behavior, a superconducting magnet was used to construct temperature-field maps near the (2,0,0) and (2,0,1/3) positions. Measurements were performed in two geometries, one with the field perpendicular to the van der Waals layers and the other with the field parallel to it.  These measurements were carried out between 148 K and 198 K.  For temperatures below 182 K, magnetic fields were applied in the range of 0 T to 1 T, whereas for temperatures above 182 K, the field range was extended up to 1.2 T.

\section{X-ray Crystal Structure}
X-ray diffraction was used to examine several crystals grown in the same batch as the ones used for neutron diffraction.  Both x-ray and neutron diffraction conclude that the crystal is monoclinic with the $C2/m$ space group.
The structure has seven unique sites. Three are Te (Te$_{1}$, Te$_{2}$, Te$_{3}$) and four are Cr (Cr$_{4}$, Cr$_{5}$, Cr$_{6}$, Cr$_{7}$). 
The refined structure, given in Table \ref {tab:StephenStructure}, is in agreement with previous work \cite{BenschSup}.  All atoms were refined anisotropically, and partially occupied sites had their occupancies freely refined. An empirical parameter to correct for secondary extinctions was used. The structures could be solved and refined in trigonal and monoclinic symmetry, but the use of the correct monoclinic setting led to significant improvements in the final refinement statistics.  Among the crystals examined by x-ray diffraction, the Cr occupancy of the Cr$_{4}$ site is nearly full ($\geq$90\%) and the Cr$_{7}$ site is nearly empty ($<$8\%).  

\begin{table}[!t]
    \centering
    \resizebox{1\linewidth}{!}{
    \def\arraystretch{1.3}
    \begin{tabular}{||c|ccccc||}
    \hline
     Atom & x & y & z & sof & U$_{eq}$ (\AA$^2$) \\
     \hline
     Te$_{1}$ & 0.29705(3) & 0.5 & 0.33216(4) & 1 & 0.01082(8) \\
     Te$_{2}$ & 0.28362(4) & 1 & 0.33337(5) & 1 & 0.01159(8) \\
     Te$_{3}$ & -0.03873(3) & 0.75064(2) & 0.16954(3) & 1 & 0.01071(7) \\
     Cr$_{4}$ & 0 & 0.5 & 0 & 0.907(6) & 0.0093(3) \\
     Cr$_{5}$ & 0.5 & 0.7649(1) & 0.5 & 1 & 0.011(1) \\
     Cr$_{6}$ & 0.24939(8) & 0.5 & -0.0101(1) & 1 & 0.011(2) \\
     Cr$_{7}$ & 0.25 & 0.25 & 0.5 & 0.022(4) & 0.004(9) \\
     
     \hline
    \end{tabular}
    }
    \caption{Atomic coordinates, site occupancies (sof),  and thermal parameters (U$_{eq}$) for monoclinic Cr\textsubscript{5}Te\textsubscript{8} with unit cell a=11.9367Å, b=7.8282Å, c=9.0541Å, and $\beta$ =131.7° determined with X-ray diffraction}
    \label{tab:StephenStructure}
\end{table}

\section{Twinning and Neutron Structural Refinement}

Crystal structure information from neutron diffraction was obtained on the same crystal (Fig. S1(a)) that was used for the magnetic structure measurements. Using neutron reflection intensities collected at 200 K and using Jana for the refinement \cite{Jana2006}, the monoclinic structure was first refined without explicitly accounting for twinning (Table \ref{tab:Neutron_noVol}). The structure refines similarly to the X-ray model, with no substantial changes to the atomic positions or occupancies. Due to the lower temperature, the thermal parameters are generally smaller than those obtained from X-ray diffraction. 
The Te thermal parameters were constrained to a common value, while the Cr sites were divided into two groups: Cr5 and Cr6 were constrained to the same value, while the intercalated Cr4 and Cr7 thermal parameters were fixed to their X-ray values. This model gives a goodness-of-fit (GoF) of 2.3.

\begin{table}[!h]
    \centering
    \resizebox{0.45\textwidth}{!}{
    \def\arraystretch{1.3}
    \begin{tabular}{||c|cccccc||}
    \hline
     Atom & x & y & z & Occ & U$_{eq}$ (\AA$^2$) & site \\
     \hline
        Te1 & 0.2963(5) & 0.5 & 0.3328(8) & 1 & 0.005(3) & 4i\\
        Te2 & 0.2850(5) & 1 & 0.3333(9) & 1 & 0.005(3) & 4i\\
        Te3 & -0.0401(4) & 0.75036(16) & 0.1672(7) & 1 & 0.005(3) & 8j\\
        Cr4 & 0 & 0.5 & 0 & 0.89(2) & 0.0093 & 2b\\
        Cr5 & 0.5 & 0.7627(4) & 0.5 & 1 & 0.004(5) & 4h\\
        Cr6 & 0.2503(6) & 0.5 & -0.0075(10) & 1 & 0.004(5) & 4i\\
        Cr7 & 0.25 & 0.25 & 0.5 & 0.094(14) & 0.0038  & 4f\\   
        
     \hline
    \end{tabular}
    }
    \caption{Initial refinement of the structure using neutron diffraction from 819 reflections at 200 K. The monoclinic unit cell is $C2/m$ with a$_{m}$ = 11.94 \AA{}, b$_{m}$ = 7.83 \AA{}, c$_{m}$ = 9.04 \AA{}, and $\beta = 131.7^{\circ}$. Twinning was not considered for this refinement.}
    \label{tab:Neutron_noVol}
\end{table}

The neutron diffraction data contained contributions from multiple monoclinic twin domains. This pseudo-merohedral twinning leads to some, but not all, integer Bragg reflections that exactly overlap. When viewed in its entirety, the combined diffraction pattern that contains the twins approximately gives the higher-symmetry trigonal metric. 
Therefore, we must include the twin domains in the refinement. 
It was observed that we could relate the twinning to three monoclinic twin domains that are related to the approximate trigonal structure through three distinct transformations:

\[
\begin{gathered}
U_1 =
\begin{pmatrix}
0 & 0 & 1\\
0 & -1 & 0\\
1 & \frac{1}{2} & \frac{1}{2}
\end{pmatrix},
\qquad
U_2 =
\begin{pmatrix}
0 & 0 & -1\\
1 & 0 & 0\\
-\frac{1}{2} & -1 & \frac{1}{2}
\end{pmatrix},
\\[1em]
U_3 =
\begin{pmatrix}
0 & 0 & 1\\
-1 & -1 & 0\\
\frac{1}{2} & -\frac{1}{2} & -\frac{1}{2}
\end{pmatrix}.
\end{gathered}
\]

The corresponding twin laws relating the monoclinic domain settings are obtained from
$\mathbf{T}_{1j}=(U_1U_j^{-1})^T$ giving,

\[
\begin{gathered}
T_{12} =
\begin{pmatrix}
-1 & 0 & 0\\
\frac{1}{2} & -\frac{1}{2} & 1\\
\frac{3}{4} & \frac{3}{4} & \frac{1}{2}
\end{pmatrix},
\\[1em]
T_{13} =
\begin{pmatrix}
1 & 0 & 0\\
\frac{1}{2} & \frac{1}{2} & 1\\
-\frac{1}{4} & -\frac{3}{4} & \frac{1}{2}
\end{pmatrix}.
\end{gathered}
\]

Applying these twin laws \cite{Jana-twins} and allowing the domain volumes to refine improves the $GoF$ to $1.93$. However, the refined twin volumes cannot be interpreted as the actual domain populations. In this refinement, the volume associated with $\mathbf{T}_{12}$ refines to $V_2=0.122$, while the volume associated with $\mathbf{T}_{13}$ refines to zero. This result is incomplete because the reduced reflection dataset contains only the integer-indexed reflections used for the structural refinement, excluding many non-integer reflections arising from the additional twin domains. Consequently, the second refined twin volume is redundant with the overall scale factor and cannot independently capture the full twinning contribution. Furthermore, refining the same model against the 170 K dataset gives $V_2=0.171$, demonstrating that the refined value is sensitive to the particular subset of reflections rather than representing a robust domain population.

\begin{table}
    \centering
    \resizebox{0.48\textwidth}{!}{
    \begin{tabular}{||c|c|ccccccc||}
    \hline
     Twin Volume & Joint Refinement & (200)$_{m}$ & (20$\overline{4}$)$_{m}$ & (40$\overline{1}$)$_{m}$ & (11$\frac{1}{2}$)$_{m}$ & (20$\frac{1}{2}$)$_{m}$ & (11$\frac{3}{2}$)$_{m}$ & Average \\
     \hline
     V$_{1}$ & 0.551(49) & 0.56(6) & 0.59(9) & 0.50(1) & 0.49(5) & 0.45(5) & 0.48(8) & 0.51(3)  \\
     V$_{2}$ & 0.308(56) & 0.30(4) & 0.32(5) & 0.36(7) & 0.33(3) & 0.35(4) & 0.32(6) & 0.33(2)  \\ 
     V$_{3}$  & 0.141(29) & 0.13(2) & 0.10(3) & 0.14(4) & 0.18(2) & 0.19(2) & 0.20(3) & 0.16(1) \\
     \hline
    \end{tabular}
    }
    \caption{ 
    Refined twin volumes obtained in different ways. Joint Refinement refers to the simultaneous refinement of all reflections from each of the twin volumes. The (HKL) columns refer to volumes that were determined from certain reflections that have no intensity contribution from twinning effects. 
    These reflection sets are labeled based on their index in the primary twin domain. For example, the forbidden ($\overline{2}1\frac{3}{2}$)$_{m}$ and ($21\frac{\overline{1}}{2}$)$_{m}$ reflections each appear as the (200)$_{m}$ when indexed as the primary domain. 
    The first three columns are nuclear reflections whereas the last three columns of reflections are from a low-temperature antiferromagnetic phase that will be reported elsewhere \cite{VaningerSup} \cite{Vaninger2025}.
    The Average column is an average of the six (HKL) columns and it does not include the Joint Refinement values.  It can be seen that the domain volumes obtained from the individual (HKL) reflections and from the Joint Refinement are in excellent agreement.}
    \label{tab:twin_volumes_1}
\end{table}

\begin{table}
    \centering
    \resizebox{0.45\textwidth}{!}{
    \def\arraystretch{1.3}
    \begin{tabular}{||c|cccccc||}
    \hline
     Atom & x & y & z & Occ & U$_{eq}$ (\AA$^2$) & site \\
     \hline
     Te1 & 0.2961(8) & 0.5 & 0.332(2) & 1 & 0.008(7) & 4i \\
     Te2 & 0.2848(9) & 1 & 0.332(2) & 1 & 0.009(6) & 4i \\
     Te3 & -0.0389(6) & 0.7508(3) & 0.167(1) & 1 & 0.007(5) & 8j \\
     Cr4 & 0 & 0.5 & 0 & 0.996(40) & 0.012(13)  & 2b \\
     Cr5 & 0.5 & 0.7654(9) & 0.5 & 1 & 0.009(10) & 4h  \\
     Cr6 & 0.251(1) & 0.5 & -0.006(1) & 1 & 0.004(11) & 4i  \\
     Cr7 & 0.25 & 0.25 & 0.5 & 0 & 0.0038  & 4f\\
     
     \hline
    \end{tabular}
    }
    \caption{Refinement of the crystal structure using neutron diffraction from 819 reflections at 200 K. Reflections from the full dataset of all three twin domains were used and the corresponding twin laws were applied. The twin volumes were determined to be $V_1 = 0.55$, $V_2 = 0.31$, and $V_3 = 0.14$. The Cr7 occupancy refined to a small negative value (-0.022(24)) overlapping zero and it was therefore forced to 0 for the final refinement.}
    \label{tab:Neutron_MeasVol}
\end{table}

The twin domain populations were therefore determined using all of the reflections that contain each of the contributions from the three individual domains. 
The large combined dataset is generated by reducing the 200K CORELLI neutron measurement in three different settings, one for each twin domain and combining these into a single large dataset.
The resulting domain volumes were determined to be $V_1=0.55$, $V_2=0.31$, and $V_3=0.14$, with $V_1$ corresponding to the primary domain considered above. 
These values for the volumes were independently checked by comparing the intensities of several specific reflections isolated from each domain.
These were found to be consistent across the measured datasets, as shown in Table \ref{tab:twin_volumes_1}. 

Using the above-determined twin domain volumes, the final crystal structure refinement was performed and the result is  shown in Table \ref{tab:Neutron_MeasVol}.
As can be seen, the Cr4 site is now fully occupied while the Cr7 is essentially empty. The site occupancy is the most consequential result of carefully considering the twin domains. Further, we note that the occupancy brings the crystal structure to the stoichiometric ratio of five Cr atoms to eight Te atoms.
These twin volumes were used in the subsequent magnetic refinement discussed below.

\section{Magnetic Modulation Refinement}
\label{sec:magnetic_structure_refinement}

Here we discuss
the refinement procedure used to determine the modulated magnetic
structure from the measured satellite intensities. 
The observed magnetic modulation satellites are described by a single wavevector, \(\vec{k}\), that corresponds to a tripling of the unit cell along the direction perpendicular to the van der Waals layers. Refinement of the modulated magnetic structure employed the allowed magnetic superspace symmetries for the crystal.
The parameters of the crystal structure, determined above, were fixed and incorporated into the calculation of the magnetic structure. 
Importantly, pseudo-merohedral twinning causes satellites from different twin volumes to overlap so that related satellite pairs that would otherwise have the same intensity exhibit different intensities.  
Therefore, the magnetic structure refinement included the twinning, using the measured twin volumes.

\subsection{Magnetic Satellite Intensities}
\label{sec:magnetic_intensity_scale}

\begin{figure}[!t]
    \centering
    \includegraphics[width=0.8\linewidth]{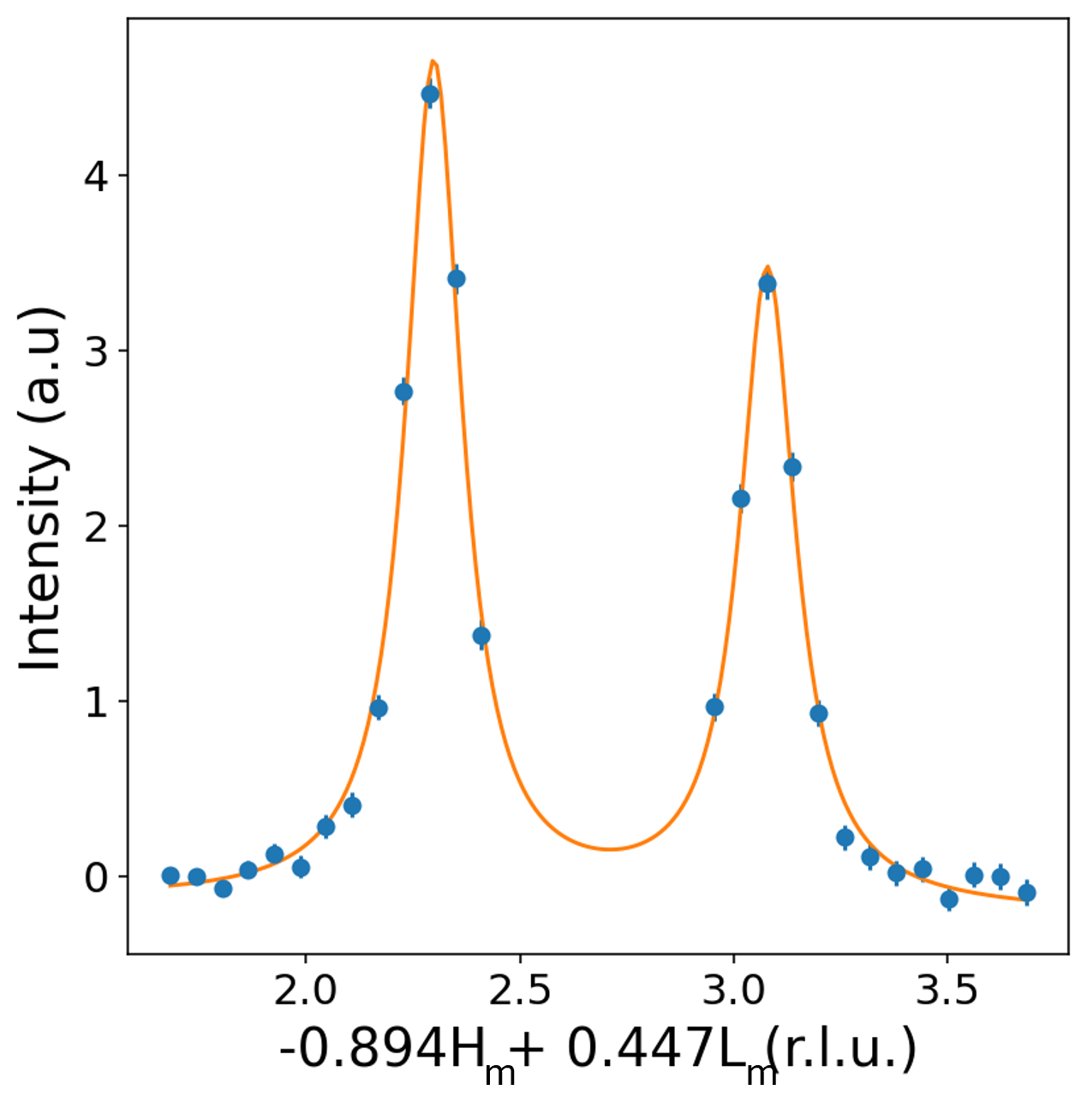}
    \caption{170K manual linescan along the propagation vector and refinement of the satelites near $(\bar{2}22)_m$}.
    \label{fig:ManualFitLinescans}
\end{figure}

The intensity of the magnetic satellite reflections were extracted by manual integration (fit to Lorentzian) along a diagonal line in the (H0L)$_m$ plane, defined by $-0.894H_m + 0.447L_m$ in the monoclinic space group.
In many cases, the central Bragg reflection interfered with the satellite peak. To address this, the Bragg contribution was subtracted using an equivalent line scan collected at 200 K. As the central Bragg reflections at the different temperatures do not overlap perfectly this subtraction introduced an artifact that was addressed by removing the residual data points near the center of the scan. Due to the $q$-dependence of the magnetic form factor and peak overlap due to the pseudo-merohedral twinning, the $+\vec{k}$ and $-\vec{k}$ satellites have different intensities. These peaks were modeled with Lorentzian functions, as shown in Fig. \ref{fig:ManualFitLinescans}. In total, 72 satellite reflections were refined.

\begin{figure}[!b]
    \centering
    \includegraphics[width=0.5\linewidth]{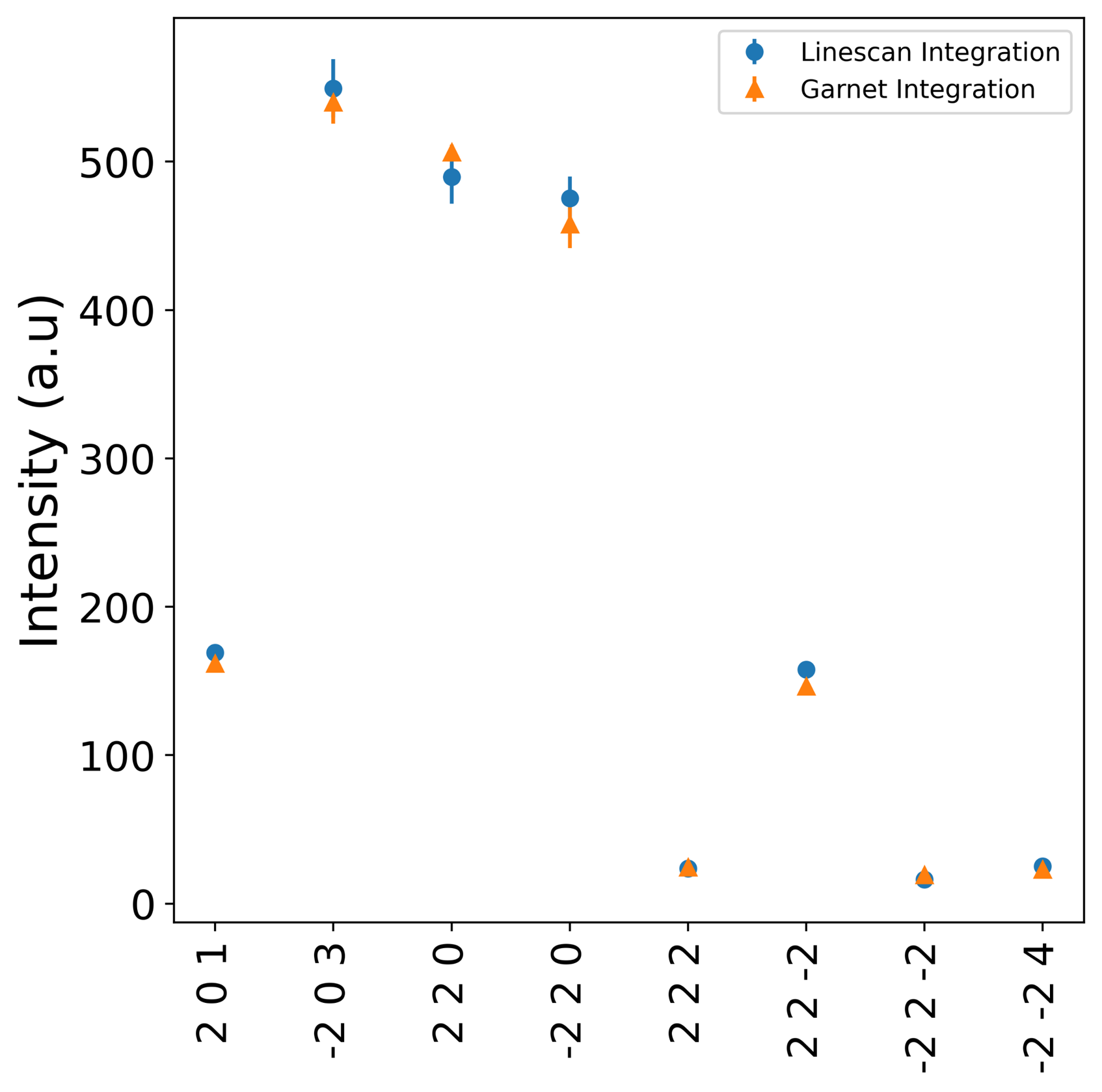}
    \caption{Showing the consistency of using a scale factor that multiplies the intensities determined from manually integrated integer reflections to those determined by the Garnet integration used for the crystal structure analysis. The data shown is for reflections at 200K, with a scale factor of 35000. The reflections are indexed in monoclinic. This procedure, which is necessary to determine magnetic moment magnitudes, was also used at the other temperatures. }
    \label{fig:integrationScaleFactor}
\end{figure}

To determine the magnetic moment magnitude, the manually refined peaks for the magnetic structure need to be scaled to the Garnet-integrated integer reflections. This was accomplished by using additional line scans at each temperature for a subset of non-magnetic integer reflections. For each set of equivalent peaks, an average scale factor was determined that, when applied to the manually-integrated data, gives the Garnet-integrated intensity.  The process is illustrated in Fig. \ref{fig:integrationScaleFactor} for the 200K data. For the 170 K data, the resulting scale factor is $7300 \pm 400$. Repeating this procedure for the 6 K data yielded a scale factor of $12000 \pm 1000$.

\subsection{Magnet Moment Modulation}

In the case of magnetic modulations, the moment on atom \( j \) is expressed as a Fourier expansion that captures its periodic variation of the moments with respect to the magnetic lattice sites, \(\vec{r}_j \):

\vspace{-16pt}
\begin{equation}
\vec{m}_j(x_4) = \vec{u}_j \cos(2\pi x_4) + \vec{v}_j \sin(2\pi x_4),
\label{eq:uv_modulation}
\end{equation}
\vspace{-12pt}

\noindent where \(\vec{k}\) is the modulation vector, \( x_4 = \vec{k} \cdot \vec{r}_j + \phi_j \) is the internal modulation coordinate with an offset phase angle, $\phi_{j}$. 
The two vectors \( \vec{u}_j \) and \( \vec{v}_j \) correspond to the real and imaginary parts of the first-order Fourier component. 
Modulations propagate from $\vec{u}$ to $\vec{v}$, therefore the shape of the modulation is determined by their relative orientation and magnitude. 
A purely sinusoidal modulation of the moment magnitude occurs when one of \( \vec{u}_j \) or \( \vec{v}_j \) vanishes.
A circular or helical modulation has a constant  moment magnitude throughout the modulation and this situation occurs when \( |\vec{u}_j| = |\vec{v}_j| \) and \( \vec{u}_j \perp \vec{v}_j \). An elliptical modulation results when \( |\vec{u}_j| \neq |\vec{v}_j| \) which results in the moment lengths oscillating with the modulation.

\subsection{Magnetic Modulation Refinement}
\label{sec:initial_model}

\begin{figure}[!h]
    \centering
    \includegraphics[width=0.75\linewidth]{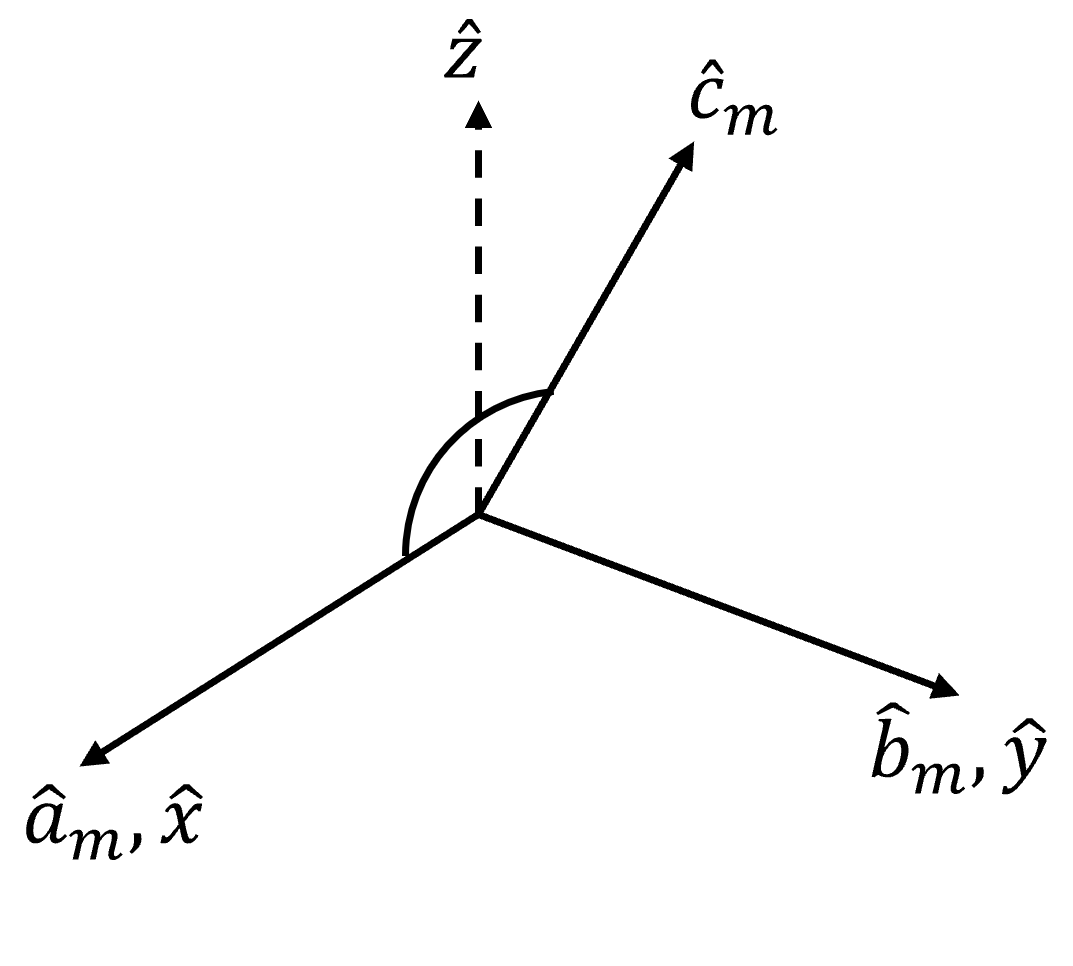}
    \caption{The internal Jana2006 coordinate system ($\vec{x}, \vec{y}, \vec{z}$) overlaid onto the monoclinic unit cell ($\vec{a}_{m}, \vec{b}_{m}, \vec{c}_{m}$). $\vec{a}_m$ and $\vec{b}_m$ lie simply along the $\vec{x}$ and $\vec{y}$ axes respectively. $\vec{z}$ however is more complicated, lying between $\vec{a}_m$ and $\vec{c}_m$ at a position that is normal to both $\vec{x}$ and $\vec{y}$}
    \label{fig:Jana_Coord}
\end{figure}

For the parent crystal symmetry, $C2/m$, and the magnetic propagation vector under consideration, two magnetic superspace symmetries are possible: $C2/m.1'(a0g)00s$ (symmetry-1) and $C2/m.1'(a0g)0ss$ (symmetry-2) \cite{PerezMato2012}.  
Table \ref{tab:mod_c2/m_rules} summarizes the symmetry restrictions imposed on the magnetic Fourier components 
at each Cr site for these two superspace symmetries. The Cartesian coordinate system 
($\vec{x}, \vec{y}, \vec{z}$) employed in the Jana2006 refinement does not coincide with the monoclinic 
crystallographic basis ($\vec{a}_m, \vec{b}_m, \vec{c}_m$). The relationship between these coordinate systems is 
illustrated in Fig. \ref{fig:Jana_Coord}. The $\vec{x}$ and $\vec{y}$ axes are parallel to 
$\vec{a}_m$ and $\vec{b}_m$, respectively, while $\vec{z}$ lies within the $\vec{a}_m$--$\vec{c}_m$ 
plane and it is perpendicular to both $\vec{x}$ and $\vec{y}$.

\begin{table}[!h]
    \centering
    \begin{tabular}{||c|cc||}
    \hline
        symmetry-1 & $\vec{u}$ & $\vec{v}$ \\
         \hline
       Cr4  & (0,1,0) & (0,0,0) \\
       Cr5  & (0,1,0) & (1,0,1) \\
       Cr6  & (0,1,0) & (0,1,0) \\
       \hline
       symmetry-2 & $\vec{u}$ & $\vec{v}$ \\
         \hline
       Cr4  & (1,0,1) & (0,0,0) \\
       Cr5  & (1,0,1) & (0,1,0) \\
       Cr6  & (1,0,1) & (1,0,1) \\
       \hline
    \end{tabular}
    \caption{Magnetic modulation super-space symmetry moment rules. $\vec{u}$ and $\vec{v}$ are the Fourier coefficients describing the amplitude and phase of the modulation. "1" means that the moment is allowed in that direction, whereas a "0" means that it is forbidden. The Cr7 site is not considered due to its negligible occupancy.}
    \label{tab:mod_c2/m_rules}
\end{table}

Refinements were constructed using the
symmetry restrictions in Table \ref{tab:mod_c2/m_rules}. Three physical constraints were initially imposed:

\begin{enumerate}[nosep]
    \item The magnetic modulation has constant moment magnitude.
    \item Cr5 and Cr6 have the same moment magnitude.
    \item No moment assigned to the Cr4 site.
\end{enumerate}
\vspace{+16pt}

These constraints were imposed to establish a stable starting model rather
than to assume the final magnetic structure and the constraints were subsequently relaxed stepwise and tested. In particular, relaxing all of
these constraints simultaneously introduces additional parameters that are
strongly correlated by the limited set of measured magnetic intensities. 

The first condition corresponds to a circular modulation. In terms of the
Fourier coefficients, a constant-magnitude circular modulation satisfies,

\vspace{-24pt}
\begin{equation}
|\mathbf{u}| = |\mathbf{v}|,
\qquad
\mathbf{u}\cdot\mathbf{v}=0.
\label{eq:circular_condition}
\end{equation}
\vspace{-24pt}

\noindent and it is easily enforced for Cr5 in both symmetries but it is impossible to satisfy for Cr6 in symmetry-1. 
Because Jana only allows linear functions as restrictions \cite{Jana2006}, spherical coordinates were used, which allows for the magnitude and orientation of the modulation to be independently controlled.

\begin{figure}[!h]
    \centering
    \includegraphics[width=0.95\linewidth]{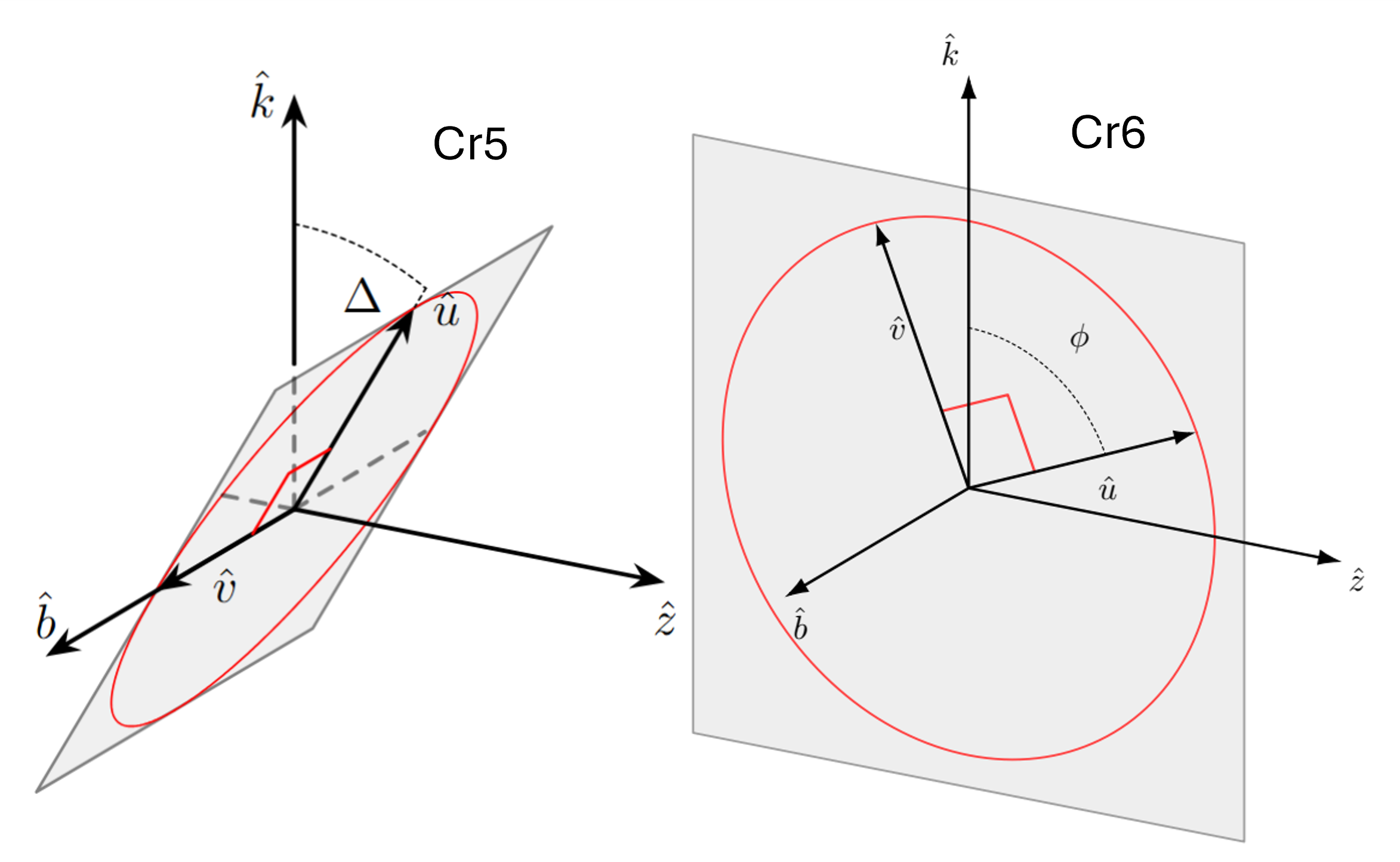}
    \caption{Modulation geometries for the Cr5 (left) and Cr6 (right) sites in symmetry-2. The orthogonal
    coordinate system is defined by $\hat{k}$, $\hat{b}$, and $\hat{z}$, where $\hat{k}$ is the propagation vector of the modulation, 
    $\hat{b}$ is parallel to $\vec{b}_m$, and $\hat{z}$ is defined in Figure \ref{fig:Jana_Coord}.
    The unit vectors
    $\hat{u}$ and $\hat{v}$ describe the orthogonal directions of the Fourier components in eq.(1) and define the modulation
    plane (shaded gray). The red circles illustrate the circular modulation of the magnetic moments.
    For Cr5, $\Delta$ describes the canting of the modulation plane. For Cr6 the modulation
    plane is fixed and $\phi$, given in eq.(1), describes the phase of the modulation within that plane.}
    \label{fig:MagModModel}
\end{figure}

Figure \ref{fig:MagModModel} shows the coordinate system ($\vec{k}, \vec{b}_m, \vec{z}$) used for the refinements. 
For Cr5, the u-v plane makes an angle $\Delta$ with the modulation vector, $\vec{k}$. It is shown for symmetry-2 in Figure \ref{fig:MagModModel}; for symmetry-1, u and v are swapped.
For Cr6, both vectors are in the ($\vec{k}, \vec{z}$) plane in symmetry-2 with phase angle $\phi$, as shown in Figure \ref{fig:MagModModel}. 
In symmetry-1, Cr6 cannot have a constant magnitude of the modulated moment because u and v are colinear. It is noted that a constant unmodulated moment along b for Cr6 would affect the intensity of the integer Bragg peaks, which was not observed in the structural refinement at this temperature.

The two $C2/m$-based superspace symmetries were investigated
independently by constructing an initial model for each
symmetry and subsequently relaxing the applicable constraints.
The resulting refinements are
summarized in Table~\ref{tab:constraint_models} and discussed below, starting with refinements in symmetry-2. 

\begin{table}[ht]
    \centering
    \scriptsize
    \setlength{\tabcolsep}{3pt}
    \begin{tabular}{cccccccc}
        \hline
        Model & Sym. & GoF &
        $M_{\mathrm{Cr4}}$ &
        $M_{\mathrm{Cr5}}$ &
        $M_{\mathrm{Cr6}}$ &
        $\Delta$ ($^\circ$) &
        $\phi$ ($^\circ$) \\
        \hline
        1 & 2 & 2.05 & 0 & 1.80(3) & 1.80(3)
          & 22.2(16) & 67.8(16) \\
        2 & 2 & 3.45 & 0 & 4.8(9) & 1.7(10)
          & 6.7(9) & 288(28) \\
        3 & 2 & 2.07 & 0 & 1.9(3) & 1.7(3)
          & 22.2(16) & 67.8(3) \\
        4 & 2 & 2.10 & 0.039(800) & 1.80(3) & 1.80(3)
          & 22.3(18) & 67.8(2) \\
        \hline
        5 & 1 & 3.14 & 0 & 3.05(10) & 6.69(199)
          & 8.1(53) & na \\
        6 & 1 & 1.86 & 0 & 3.32(4) & 4.5(17)
          & 6.6(31) & na \\
        7 & 1 & 3.10 & 0.83(463) & 3.05(10) & 6.69(199)
          & 10.4(53) & na \\
        \hline
    \end{tabular}
    \caption{Refinements of the MCAFM phase grouped by superspace symmetry. Each model is described in the text. 
    Magnetic moment magnitudes are given in $\mu_B$. 
    $\Delta$ only applies to Cr5. 
    $\phi$ only applies to Cr6 in symmetry-2; in symmetry-1 the Cr6 moment is confined to modulate along $\vec{b}_m$. }
    \label{tab:constraint_models}
\end{table}

\subsubsection{Symmetry-2 Refinements}

\begin{figure}[!b]
    \centering
    \includegraphics[width=1\linewidth]
    {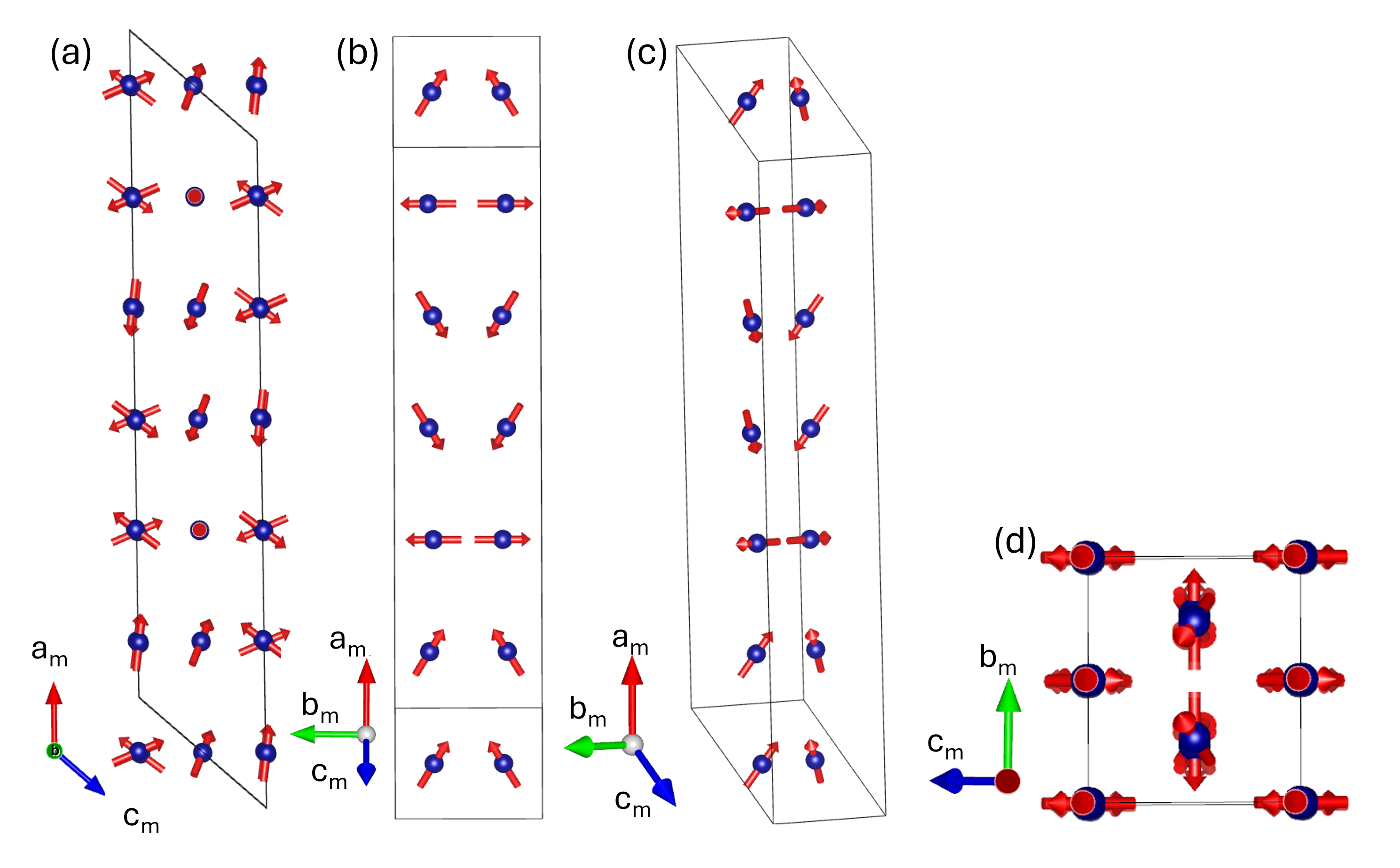}
    \caption{
    Magnetic modulation structure for Model 1. The modulated moment orientions are different
    for Cr5 and Cr6, while they have the same magnetic moment.}
    \label{fig:initial_modulation}
\end{figure}

\begin{figure}[ht]
    \centering
    \includegraphics[width=1\linewidth]
    {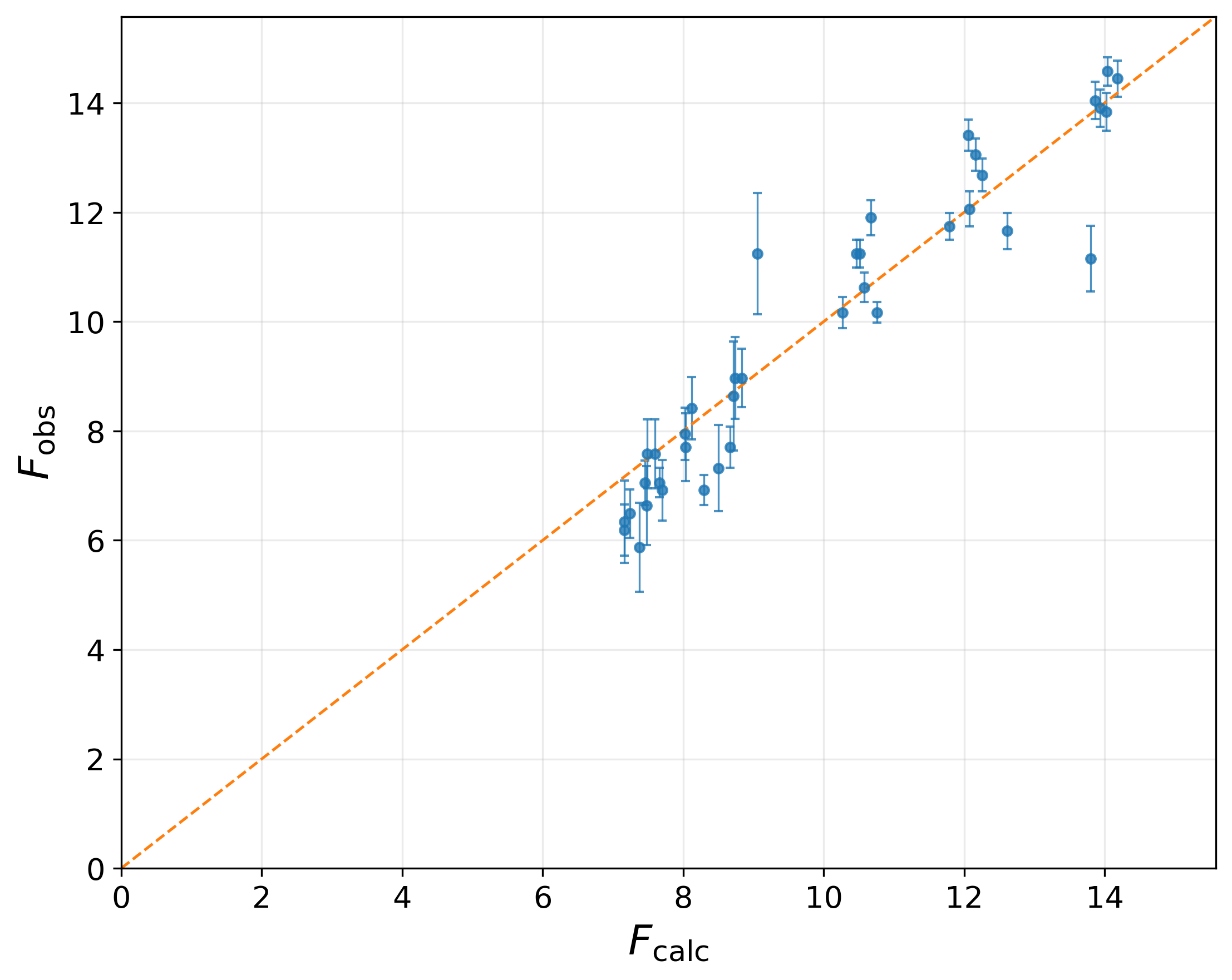}
    \caption{Observed ($F_{\mathrm{obs}}$) versus calculated
    ($F_{\mathrm{calc}}$) magnetic structure-factor 
    for the modulated magnetic structure of Model 1, demonstrating the good agreement between the model and the data. The dashed line
    is the line of perfect agreement between observed and
    calculated magnetic structure factor.}
    \label{fig:Fobs_vs_Fcalc}
\end{figure}

\textbf{Model 1}: All constraints, 1 through 3 mentioned above, were applied. 
This produces a three-unit-cell magnetic structure in which Cr5 and Cr6 have distinct modulation directions but the same moment magnitude, which refined to $1.80(3)\,\mu_B$. 
The refined model is displayed in Fig.~\ref{fig:initial_modulation} and in the manuscript. 
The quality of refinement is very good, with a goodness of fit, $\mathrm{GoF}=2.05$.
The good agreement between model and data is also illustrated in Fig.~\ref{fig:Fobs_vs_Fcalc}, which compares the observed and refined magnetic structure factors. 

\textbf{Model 2}: 
Model 1 was modified to allow a modulated moment to refine on the Cr4 site. Under symmetry-2, the absence
of a $\vec{v}$ component restricts the Cr4 moment to a sinusoidal modulation in the $x$--$z$ plane.  
The refined Cr4 moment is
$0.039 \pm 0.8\,\mu_B$, which is indistinguishable from zero within uncertainty. Allowing this additional
degree of freedom does not improve the refinement.
The refined moment magnitudes on Cr5 and Cr6 remain unchanged to within the reported precision, indicating that allowing a modulated moment on Cr4 has a negligible
effect on the refined modulations of the other Cr sites.
We also note that the Cr4 site does not exhibit an ordered moment in the ferromagnetic phase.

\textbf{Model 3}: 
The constraint of model 1, requiring equal moment magnitudes on Cr5 and Cr6, was then relaxed while retaining circular
modulations on both sites. The two moment magnitudes overlap within uncertainty, while the goodness-of-fit is essentially unchanged. Therefore, there is no evidence for different moment
magnitudes on the two sites.

\textbf{Model 4}: 
The assumption of circular modulation was relaxed by allowing the Cr5 and Cr6 modulations to become elliptical, which allows the magnetic moment magnitude to vary throughout the modulation. The resulting
refinement gives a poor goodness-of-fit and it produces a moment on Cr5 reaching approximately
$4.8\,\mu_B$. This moment magnitude is not physically reasonable for $Cr^{3+}$ expected for this system.  Therefore, the refinement does not support the elliptical modulation.

\subsubsection{Symmetry-1 Refinements}
Unlike symmetry-2, the symmetry restrictions on Cr6 in symmetry-1 do not permit a circular modulation.
Instead, the Cr6 moment is restricted to a sinusoidal modulation along $\vec{b}_m$. 
\vspace{8pt}

\textbf{Model 5}: 
There is a circular modulation on Cr5, a sinusoidal modulation of the moment along b for Cr6, and no moment on Cr4. The moment magnitudes on Cr5 and Cr6 are refined
independently.
The resulting refinement gives a poor goodness-of-fit and the refined moment magnitude on Cr6 substantially exceeds a physically reasonable value for $Cr^{3+}$.

\textbf{Model 6}: 
The circular modulation constraint on Cr5 was relaxed, allowing an elliptical
modulation while retaining the sinusoidal modulation on Cr6. Although it improves the goodness-of-fit, the refined moment magnitudes become unreasonably large, and unphysically larger than in the FM phase.

\textbf{Model 7}: 
Finally, a modulated moment was allowed to refine on Cr4 while retaining the modulation conditions
of Model 6. Under symmetry-1, the absence of a $\vec{v}$ component restricts the Cr4 moment
to a sinusoidal modulation along $\vec{b}_m$. The goodness-of-fit is poor and the refined Cr4 moment of $0.83(463)\,\mu_B$ is
indistinguishable from zero within the very large uncertainty.

\vspace{8pt}
In conclusion, Model 1 therefore provides the best description of the data.

\subsection{Lower-Symmetry Superspace Refinements}

The above models assume that the magnetic modulation obeys the $C2/m$-based superspace symmetry. Because magnetic ordering can lower the symmetry of the parent crystal structure, lower-symmetry superspace groups were also investigated. The additional parent symmetries considered were $P2_1/m$, $P2/m$, $Cm$, and $C2$, corresponding to different restrictions on the allowed Fourier components at the Cr5 and Cr6 sites. 

Across the tested superspace symmetries, the refinements consistently favor a similar modulation geometry to that of model 1 of the $C2/m$ of the crystal. In particular, the Cr5 modulation remains as best described by a modulation plane tilted by approximately $20^\circ$ relative to the modulation direction, while the Cr6 moment remains k-z plane. Allowing the Cr5 or Cr6 modulation to adopt alternative orientations generally worsens the refinement and produces poorly constrained or unusually large moment magnitudes. Constraining Cr5 and Cr6 to share the same modulation likewise does not improve the refinement.

The lower-symmetry refinements therefore confirm several robust features of the magnetic structure identified in model 1. Physically reasonable models give moment magnitudes of approximately $1.6$--$1.8\mu_B$, with distinct modulations on the Cr5 and Cr6 sites and no statistically significant modulated moment on Cr4. The principal features of the modulation are thus largely independent of the particular lower-symmetry superspace description.
The full set of lower-symmetry refinements and their parameterizations are described elsewhere \cite{Vaninger2025}.

\section{Confirmation of Modulation on a Second Crystal}

To confirm the existence of the magnetic modulation in a second sample, the 66 mg crystal (Fig \ref{fig:Samples}(b)) was investigated at the University of Missouri Research Reactor (MURR) using a triple-axis instrument (TRIAX) set at a wavelength of 2.36 Å.  Pyrolytic graphite (PG) (002) was used for the monochromator and the analyzer. A graphite filter was used to suppress harmonics of the fundamental wavelength, and the collimation was 80-80-60-60.  The crystal was aligned in the (H0L) scattering plane.

\begin{figure}[!h]
    \centering
    \includegraphics[width=1\linewidth]{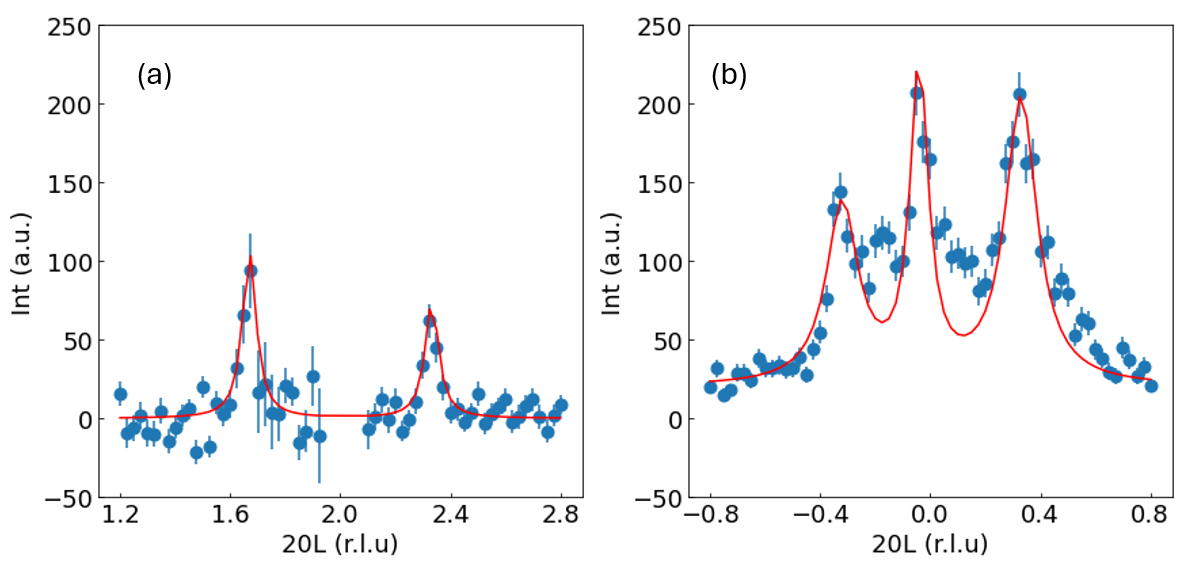}
    \caption{Magnetic satellites at 170 K are observed at $\Delta L =\pm 1/3$ from the Bragg points for a second crystal that was measured on TRIAX.  (a) shows the (202) region measured along L.  Because of high background, data taken at 150 K (where no satellites are observed) was subtracted from the data taken at 170 K.  (b) shows the (200) region where the central nuclear (200) Bragg peak is also visible. Solid lines are a guide the eye.}
    \label{fig:Triax_1}
\end{figure}

\begin{figure}[!h]
    \centering
    \includegraphics[width=1\linewidth]{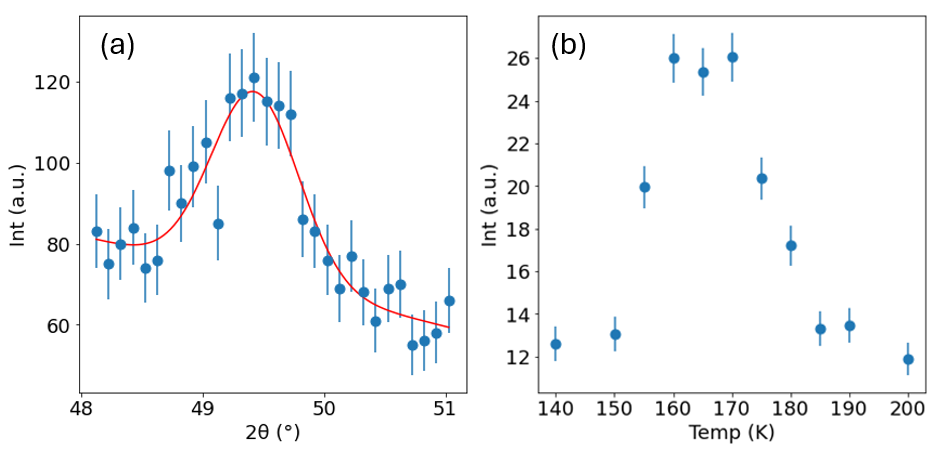}
    \caption{Results for the second crystal studied. (a) radial scan taken through the (2,0,2+$\frac{1}{3}$) satellite reflection. The solid line is a Lorentzian refinement used to extract intensity. (b) The temperature dependence of the (2,0,2+$\frac{1}{3}$) satellite intensity.  The temperature dependence agrees well with the measurement on the first crystal reported in the manuscript.}
    \label{fig:TRIAX_2}
\end{figure}

Figure \ref{fig:Triax_1} confirms the existence of the satellites from the modulation at 170 K in the vicinity of both the (200) and (202) Bragg positions.  Fig. \ref{fig:TRIAX_2}(a) shows a radial scan through the satellite at (2,0,2+$\frac{1}{3}$) and the satellite intensity was dertermined from such scans.  Fig. \ref{fig:TRIAX_2}(b) shows that the temperature dependence of the satellite intensity for the second crystal (Fig. \ref{fig:Samples}(b)) is nearly identical to that shown in Fig. 3(a) of the manuscript for the first crystal (Fig. \ref{fig:Samples}(a)) .

